%% file: main.tex
\documentclass[11pt]{article}

\usepackage[utf8]{inputenc}
\usepackage[T1]{fontenc}
\usepackage{lmodern}
\usepackage{microtype}
\usepackage{geometry}
\usepackage{graphicx}
\usepackage{booktabs}
\usepackage{array}
\usepackage{tabularx}
\usepackage{enumitem}
\usepackage{xcolor}
\usepackage{hyperref}
\usepackage{natbib}
\usepackage{amsmath}
\usepackage{caption}
\usepackage{quantikz}
\usepackage{authblk}

\hypersetup{colorlinks=true, linkcolor=blue, citecolor=blue, urlcolor=blue}



\input{tables/numbers}

\title{Quantum Machine-Learning Heads on DeepVariant Representations:\\
Accuracy, Attribution and the Path to Quantum Hardware}
\author[1]{Javier Lazaro}
\author[2]{Nicol\'as Fern\'andez-Otero}
\author[3]{Jorge V\'azquez-P\'erez}
\author[3]{Jos\'e Daniel Viqueira}
\affil[1]{FSAS International Quantum Center, Fujitsu, Spain}
\affil[2]{Universidade de Santiago de Compostela, Spain}
\affil[3]{Galicia Supercomputing Center (CESGA), Santiago de Compostela, Spain}

\date{}

\begin{document}
\maketitle

\begin{abstract}
Before quantum machine learning (QML) can be useful in genomics, it has to work inside the pipelines that produce genomic results. Yet it is often evaluated on isolated benchmarks. We measure what a quantum component adds when it is attached to DeepVariant, a mature deep-learning variant caller, and what changes when it is moved from simulation to a quantum computer. Internal DeepVariant representations from Illumina and Oxford Nanopore Technologies (ONT) data are classified by hybrid variational quantum classifiers (VQCs) and by quantum-kernel models, and compared with classical heads trained on the same inputs. On a held-out individual, a 5-qubit VQC falls within the range of a classical head across five training seeds, whereas a 3-qubit VQC makes clearly more errors. Multimodal quantum kernels reduce errors relative to DeepVariant by a similar amount as a classical kernel and a classical fusion head trained on the same data; the gain therefore arises from the representation and from multimodal fusion, not from the quantum component. Finally, we follow the VQC heads through finite-shot training, a calibrated noise model and execution on the QMIO quantum computer. In emulation, finite shots cause no appreciable loss, and neither does simulated noise when the model is trained with it. On the quantum computer the outcome differs. Under three increasingly strict versions of the protocol, the same 3-qubit model misclassifies between \ErrAttTwoTrFakeEvQMIO{} and \ErrAttThreeTrFakeEvQMIOMax{} of \NSub{} candidates, whereas with the noise model built from the calibration in force it misclassifies \ErrAttOneTrFakeEvFakeCalQ{} or \ErrAttThreeTrFakeEvFakeCalQMax{}, and a model trained without noise makes fewer errors on the device than the model trained with the noise model. These results provide a realistic assessment of where QML currently stands in a genomic workflow. They do not show a quantum advantage, but they provide a reusable protocol for evaluating future quantum models in genomic pipelines.
\end{abstract}

\input{sections/01_introduction}
\input{sections/02_related_work}
\input{sections/03_methods}
\input{sections/04_results}
\input{sections/05_discussion}
\input{sections/06_limitations}
\input{sections/07_conclusion}
\input{sections/08_declarations}

\bibliographystyle{plainnat}
\bibliography{refs}

\clearpage
\appendix
\input{supplementary/supplementary}

\end{document}

%% file: tables/numbers.tex
\newcommand{\NIll}{183,851}
\newcommand{\ErrDVIll}{179}
\newcommand{\ErrUniMedIll}{180}
\newcommand{\ErrUniMinIll}{169}
\newcommand{\ErrUniMaxIll}{206}

\newcommand{\ErrHybSMinIll}{56}
\newcommand{\ErrHybSMaxIll}{70}
\newcommand{\ErrHybGMedIll}{53}
\newcommand{\ErrHybGMinIll}{44}
\newcommand{\ErrHybGMaxIll}{84}
\newcommand{\ErrAEthirtytwoIll}{198}
\newcommand{\ErrAEeightIll}{284}
\newcommand{\ErrAEthirtytwoPSIll}{202}
\newcommand{\ErrAEeightPSIll}{229}
\newcommand{\ErrRBFgwIll}{54}

\newcommand{\ErrQKdualGWIll}{48}
\newcommand{\ErrQKfusedGWIll}{67}
\newcommand{\ErrRBFsimpleIll}{62}
\newcommand{\ErrQKconcatSimpleIll}{46}
\newcommand{\NOnt}{409,353}
\newcommand{\ErrDVOnt}{712}
\newcommand{\ErrUniMedOnt}{598}
\newcommand{\ErrUniMinOnt}{597}
\newcommand{\ErrUniMaxOnt}{612}

\newcommand{\ErrHybSMinOnt}{464}
\newcommand{\ErrHybSMaxOnt}{474}
\newcommand{\ErrHybGMedOnt}{474}
\newcommand{\ErrHybGMinOnt}{462}
\newcommand{\ErrHybGMaxOnt}{476}
\newcommand{\ErrAEthirtytwoOnt}{605}
\newcommand{\ErrAEeightOnt}{698}
\newcommand{\ErrAEthirtytwoPSOnt}{597}
\newcommand{\ErrAEeightPSOnt}{685}
\newcommand{\ErrRBFgwOnt}{473}
\newcommand{\ErrQKconcatGWOnt}{471}

\newcommand{\ErrQKfusedGWOnt}{468}
\newcommand{\ErrRBFsimpleOnt}{477}
\newcommand{\ErrQKconcatSimpleOnt}{461}
\newcommand{\ErrAEeightFakeIll}{240}
\newcommand{\NSub}{999}
\newcommand{\ErrSubDV}{3}

\newcommand{\ErrXTrIdealEvIdeal}{229}

\newcommand{\FPXTrIdealEvIdeal}{149}

\newcommand{\ErrXTrIdealEvFake}{2,686}

\newcommand{\FPXTrIdealEvFake}{825}
\newcommand{\FNXTrIdealEvFake}{12}
\newcommand{\ErrXTrFakeEvIdeal}{252}

\newcommand{\ErrXTrFakeEvFake}{240}

\newcommand{\HepochPSAEeightIll}{3.31}
\newcommand{\HtotPSAEeightIll}{33.1}
\newcommand{\VQPUPSAEthirtytwoIll}{15}

\newcommand{\VQPUPSAEthirtytwoOnt}{30}
\newcommand{\HepochPSAEthirtytwoOnt}{9.47}
\newcommand{\HtotPSAEthirtytwoOnt}{94.7}

\newcommand{\QMIOWallMin}{26.3}
\newcommand{\QMIOSecPerCircuit}{1.6}

\newcommand{\QMIOShots}{1,000}
\newcommand{\QMIOQubits}{13, 6, 12}
\newcommand{\DepthAEeightQMIO}{139}
\newcommand{\ECRAEeightQMIO}{30}
\newcommand{\DepthAEeightFake}{147}
\newcommand{\ECRAEeightFake}{30}
\newcommand{\DepthAEthirtytwoRef}{457}
\newcommand{\ECRAEthirtytwoRef}{132}
\newcommand{\NHomRefSub}{322}

\newcommand{\NHomAltSub}{299}

\newcommand{\NAttemptsWord}{three}
\newcommand{\AttTrainQubitsOne}{21, 20, 24}
\newcommand{\AttTrainQubitsTwo}{21, 20, 24}

\newcommand{\ErrAllHetSub}{621}

\newcommand{\ErrAttOneTrFakeEvFakeCalQ}{2}

\newcommand{\ErrAttOneTrFakeEvQMIO}{619}
\newcommand{\MacroFAttOneTrFakeEvQMIO}{0.24}

\newcommand{\PredHetAttOneTrFakeEvQMIO}{910}

\newcommand{\ErrAttTwoTrFakeEvQMIO}{518}
\newcommand{\MacroFAttTwoTrFakeEvQMIO}{0.44}

\newcommand{\CmHomRefAsHomAltAttTwoTrFakeEvQMIO}{315}

\newcommand{\ErrAttThreeTrIdealEvFakeCalQMin}{3}
\newcommand{\ErrAttThreeTrIdealEvFakeCalQMax}{19}

\newcommand{\ErrAttThreeTrIdealEvQMIOMin}{623}
\newcommand{\ErrAttThreeTrIdealEvQMIOMax}{640}
\newcommand{\MacroFAttThreeTrIdealEvQMIOMin}{0.20}
\newcommand{\MacroFAttThreeTrIdealEvQMIOMax}{0.25}

\newcommand{\PredHetAttThreeTrIdealEvQMIO}{899}

\newcommand{\ErrAttThreeTrFakeEvFakeCalQMin}{2}
\newcommand{\ErrAttThreeTrFakeEvFakeCalQMax}{3}

\newcommand{\ErrAttThreeTrFakeEvQMIOMin}{811}
\newcommand{\ErrAttThreeTrFakeEvQMIOMax}{868}
\newcommand{\MacroFAttThreeTrFakeEvQMIOMin}{0.12}
\newcommand{\MacroFAttThreeTrFakeEvQMIOMax}{0.15}

\newcommand{\CmHomAltAsHomAltAttThreeTrFakeEvQMIO}{0}

\newcommand{\AgreeAttThreeTrIdealEvQMIOMin}{88}
\newcommand{\AgreeAttThreeTrIdealEvQMIOMax}{93}
\newcommand{\AgreeAttThreeTrIdealEvFakeCalQMin}{98.3}
\newcommand{\AgreeAttThreeTrFakeEvQMIOMin}{75}
\newcommand{\AgreeAttThreeTrFakeEvQMIOMax}{80}
\newcommand{\AgreeAttThreeTrFakeEvFakeCalQMin}{99.7}
\newcommand{\ErrXWTrIdealEvIdeal}{235}

\newcommand{\FPXWTrIdealEvIdeal}{151}

\newcommand{\ErrXWTrIdealEvFake}{1,394}

\newcommand{\FPXWTrIdealEvFake}{971}
\newcommand{\FNXWTrIdealEvFake}{12}

\newcommand{\GenoXWTrIdealEvFake}{411}
\newcommand{\GenoPctXWTrIdealEvFake}{29}
\newcommand{\ErrXWTrFakeEvIdeal}{297}

\newcommand{\ErrXWTrFakeEvFake}{253}

\newcommand{\VQPUFakeAttTwo}{19}

\newcommand{\HtotFakeAttTwo}{57.5}
\newcommand{\VQPUFakeAttThree}{19}

\newcommand{\HtotFakeAttThree}{57.6}
\newcommand{\NTrainIll}{402,208}
\newcommand{\NTrainOnt}{830,445}
\newcommand{\NTrainAll}{981,691}
\newcommand{\AEFitRows}{100,000}
\newcommand{\AEFitEpochs}{12}
\newcommand{\KernelCGrid}{1, 4, 16}
\newcommand{\NysGWMin}{1,024}
\newcommand{\NysGWMax}{2,048}
\newcommand{\NysSimpleMin}{3,072}
\newcommand{\NysSimpleMax}{6,143}

\newcommand{\ParamCircAEthirtytwo}{45}
\newcommand{\ParamPostAEthirtytwo}{147}
\newcommand{\ParamTotAEthirtytwo}{192}
\newcommand{\ParamCircAEeight}{27}
\newcommand{\ParamPostAEeight}{115}
\newcommand{\ParamTotAEeight}{142}

\newcommand{\ParamTotVQCMin}{142}
\newcommand{\ParamTotVQCMax}{342}
\newcommand{\ParamUniMLP}{1.3\times10^{6}}
\newcommand{\ParamHybS}{2.4\times10^{6}}
\newcommand{\ParamHybG}{2.4\times10^{6}}
\newcommand{\ParamEncoder}{1.1\times10^{6}}
\newcommand{\NTrainExplIll}{90,249}
\newcommand{\NTestExplIll}{12,068}
\newcommand{\NTrainExplOnt}{167,402}
\newcommand{\NTestExplOnt}{27,003}
\newcommand{\NTrainExplAll}{199,960}
\newcommand{\ExplAngleAEF}{0.9986}
\newcommand{\ExplAnglePCAF}{0.9967}
\newcommand{\ExplAnglePCAEpochs}{15}
\newcommand{\ExplAngleAEEpochsToPass}{2}
\newcommand{\ExplAEFitTestPct}{9}
\newcommand{\ExplSecEpochMin}{560}
\newcommand{\ExplSecEpochMax}{2,000}

\newcommand{\GenoXTrIdealEvFake}{1,849}
\newcommand{\GenoPctXTrIdealEvFake}{69}

\newcommand{\HepochRzeroAEthirtytwoOnt}{3.8}
\newcommand{\HtotRzeroAEthirtytwoOnt}{37.7}

\newcommand{\HepochPSLightAnalytic}{5.8}
\newcommand{\HepochPSLightShots}{10.9}
\newcommand{\KernelFeatMinQKMin}{31}
\newcommand{\KernelFeatMinQKMax}{33}
\newcommand{\KernelFeatMinRBF}{3}
\newcommand{\KernelFeatRatio}{10}
\newcommand{\KernelFitMinQKMin}{18}
\newcommand{\KernelFitMinQKMax}{62}
\newcommand{\KernelFitMinRBF}{58}

%% file: sections/01_introduction.tex
\section{Introduction}\label{sec:intro}

Variant calling converts aligned sequencing reads into genotype decisions and is a central step of genomic analysis. Its errors matter downstream: a missed or wrong genotype can change a clinical interpretation or bias a population study. The remaining errors concentrate in candidates that are hard for a given technology, such as those in repetitive or low-complexity sequence. Short Illumina reads and long Oxford Nanopore Technologies (ONT) reads fail in different places, so combining them is one way to reduce these errors \citep{gambardella2025joint,lazaro2026latefusion}. DeepVariant is a strong deep-learning baseline for germline small-variant calling \citep{poplin2018deepvariant}. It classifies pileup tensors with a convolutional network, and its internal representations can be reused by lightweight classifiers without returning to the reads. A companion study used such classifiers to combine the representations of Illumina and ONT data \citep{lazaro2026latefusion}. Improvements to deep-learning callers are usually incremental: they modify the network and keep the overall pipeline \citep{gurianova2026rethinking}. The representation layer is therefore a natural place to attach a new model without changing the caller.

Quantum machine learning (QML) is increasingly proposed for scientific data \citep{biamonte2017qml,cerezo2022challenges,wang2024qmlreview}. Current hardware limits the number of qubits, the circuit depth and the amount of classical data that can be loaded \citep{preskill2018nisq}. In genomics, a recent critical review finds no evidence of a QML speed-up on real data and points to trainability and data loading as open problems \citep{maurizio2025genomics}. Benchmarking adds its own difficulties. A recent review of the QML literature found that a large share of papers claim that a quantum model outperforms a classical one, while very few report the opposite \citep{bowles2024benchmarking}. With such an imbalance, a reported gain can reflect a weak baseline rather than the quantum model. In hybrid models, classical layers can explain most of the performance that is attributed to the quantum circuit \citep{kolle2024disentangling,freinberger2026hybrid}. Many studies conclude that a quantum model performs comparably to classical models in ideal simulation. On its own, this result does not show what the quantum component contributes, nor how the model behaves on a quantum computer.

Our aim is not to design the best-performing quantum model. Instead, we take established designs, hybrid variational quantum classifiers (VQCs) on the features of a frozen network \citep{mari2020transfer,schuld2020classifiers} and fidelity quantum kernels \citep{schuld2019hilbert,havlicek2019feature}, and place them inside a variant-calling pipeline. DeepVariant processes Illumina and ONT data unchanged, and its internal representations are passed to the quantum heads. Every quantum head is compared with classical heads that receive the same input, so that any difference can be attributed. We then move the VQC heads from ideal simulation towards hardware in three steps. First, expectation values are estimated from a finite number of measurement shots. Second, a noise model built from the calibration of the device is added. Third, the model is run on the QMIO quantum computer \citep{cacheiro2025qmio}. The first two steps are emulated with CUNQA, an emulator of quantum processors for HPC systems \citep{vazquez2025cunqa}.

Our working hypothesis was that quantum heads can improve on classical heads trained on the same representation. We also expected two obstacles on the way to hardware. Compressing the representation to fit a small circuit would lose information, and gains seen in simulation might not appear on a real device, even when the model is trained with a calibrated noise model. The results confirm both obstacles but not the expected improvement, and they show where the gains come from. In ideal simulation, a quantum head matches a classical head with the same input when the representation is not compressed too far, and falls behind when it is. The reduction in errors relative to DeepVariant is real, but it comes from the representation and from combining the two technologies, and classical heads obtain it as well. On the path to hardware, compression costs accuracy before any noise is present. Finite shots cause no appreciable loss, and in emulation training with the calibrated noise model removes the loss that the noise would otherwise cause. On the quantum computer, however, the 3-qubit model misclassified more than half of a test subset of \NSub{} candidates in each of \NAttemptsWord{} successive experiments, each more tightly controlled than the one before (Section~\ref{sec:res-rq3}), whereas in emulation with the calibrated noise model it misclassified two or three.

We address three research questions:
\begin{enumerate}[label=\textbf{RQ\arabic*.}, leftmargin=*]
    \item Does a quantum head improve on a classical head that receives the same DeepVariant representation?
    \item Where does the improvement of quantum heads over DeepVariant come from: the quantum component, the representation or multimodal fusion?
    \item What happens, in accuracy and in cost, when a quantum head is moved from ideal simulation to execution on current quantum hardware?
\end{enumerate}

\noindent To our knowledge, this study is the first to:
\begin{enumerate}[leftmargin=*]
    \item integrate VQCs and quantum kernels with the internal representations of a production variant caller, DeepVariant, and compare each of them with classical heads trained on the same input, on a held-out individual;
    \item fuse two sequencing technologies, Illumina and ONT, with multimodal quantum kernels;
    \item take a quantum head for variant calling from exact simulation to execution on a quantum computer, and report the compression and computational cost that this requires and the gap between calibrated emulation and the device.
\end{enumerate}

All evaluations are offline and classify the candidates already generated by DeepVariant. We do not evaluate complete variant calls and make no claim of quantum advantage or of end-to-end improvement over DeepVariant. The classical heads, the multimodal datasets and the coverage analysis are described in the companion paper \citep{lazaro2026latefusion}; here they serve as references.

%% file: sections/02_related_work.tex
\section{Related Work}\label{sec:related}

We organise this section by research question. Section~\ref{sec:rw-heads} covers quantum heads on frozen classical representations (RQ1), Section~\ref{sec:rw-kernels} quantum kernels and classical baselines (RQ2), and Section~\ref{sec:rw-hardware} the path from simulation to hardware (RQ3). Section~\ref{sec:rw-gap} places the study in genomics and states the gap.

\subsection{Quantum heads on frozen classical representations}\label{sec:rw-heads}
Variational quantum algorithms combine parametrised circuits with classical optimisation \citep{mitarai2018qcl,cerezo2021vqa,schuld2020classifiers}. In a VQC, a classical input is encoded into a quantum state, a trainable ansatz transforms the state, and measured expectation values enter a classical loss. The encoding is part of the model. It fixes the frequencies that the model can represent \citep{schuld2021encoding} and affects its robustness to noise \citep{larose2020encodings}. Angle encoding uses one qubit per feature and shallow circuits, while amplitude encoding stores $2^n$ features in $n$ qubits, but exact preparation of an arbitrary state needs a number of two-qubit gates that grows exponentially with $n$ \citep{plesch2011stateprep,araujo2021divide}. Trainability adds a further limit: gradients can vanish exponentially with system size \citep{mcclean2018barren,cerezo2021costbp,larocca2025barren}, and many commonly used models that provably avoid this can also be simulated classically once some data have been collected from a quantum device \citep{cerezo2025simulability}. These results do not rule out useful variational models, but they narrow where to look: shallow circuits on few qubits, and hybrid designs in which the quantum circuit only has to learn a small part of the model. This is the design that we adopt.

In classical-to-quantum transfer learning, a variational circuit is trained on the features of a pre-trained network \citep{mari2020transfer}. The dressed quantum circuits of that work add trainable classical layers before and after the circuit. The pattern has been applied to medical images, for example to chest X-rays \citep{decoodt2023cardiomegaly} and to mammograms \citep{azevedo2022breast}. Several studies have asked how much of the performance of such hybrids comes from the quantum part. \citet{kolle2024disentangling} trained a VQC on the output of a frozen autoencoder, so that the classification could be attributed to the circuit, and found that the classical layers explained most of the performance. On three medical tasks, \citet{freinberger2026hybrid} compared hybrid networks with classical controls that replaced only the quantum block, and found the hybrids comparable at best. On standard benchmarks, the dressed quantum circuit performed close to a classical multilayer perceptron \citep{bowles2024benchmarking}. Gradually swapping classical components for quantum ones offers a further way to isolate the quantum contribution \citep{wang2025creep}. All use benchmark and medical datasets.

We use a similar hybrid design and test whether it carries over to variant calling. Attaching the quantum model to a frozen, pre-trained caller has two practical motivations. It reuses a network that has already been trained and validated on large genomic datasets, and it leaves the quantum circuit only a small head to learn, which is what current simulators and devices can train. It does not make training faster: the quantum heads take far longer to train than a classical head (Section~\ref{sec:res-rq3}). DeepVariant stays frozen, a separately trained autoencoder compresses its representation, and a VQC with a small classical output layer classifies the result. Section~\ref{sec:methods-vqc} describes our design choices. Our classical references receive the full representation; we do not train a classical head on the compressed output, the ablation used by \citet{kolle2024disentangling}.

\subsection{Quantum kernels and classical baselines}\label{sec:rw-kernels}
Quantum kernels define a similarity between inputs through a quantum feature map. A classical kernel method, such as a support-vector machine, then does the learning \citep{schuld2019hilbert,havlicek2019feature,cortes1995svm}. Because the kernel is fixed, training reduces to a convex optimisation problem, which avoids the training difficulties of variational models \citep{schuld2019hilbert}. However, quantum kernels face other limitations. First, classical learners given the same data can match quantum kernels unless the kernel has a suitable inductive bias \citep{huang2021power,kubler2021inductive}. Second, fidelity kernels, which measure the overlap between two encoded states, can concentrate exponentially with the number of qubits \citep{thanasilp2024concentration}, which rescaling the feature map can mitigate \citep{shaydulin2022bandwidth}.

Large benchmarks support a cautious reading. \citet{schnabel2025scrutiny} trained more than 20,000 quantum kernel models of two types: fidelity kernels and projected kernels, which instead compare local measurements of the two encoded states with a classical kernel \citep{huang2021power}. Projected kernels were slightly better than classical baselines on simple datasets, but the study found no clear quantum advantage. The two types of kernel performed similarly, and circuits without entanglement did as well or better. The most important hyperparameter was the scaling of the input features, which acts as the kernel bandwidth. \citet{bowles2024benchmarking} found that quantum kernels performed like a support-vector machine with a Gaussian kernel. They also argue that one experiment cannot settle whether a quantum model is better than a classical one. Well-scoped questions and standard classical baselines are needed instead. These benchmarks use small datasets, a few hundred points per dataset in the case of \citet{schnabel2025scrutiny}. Our test sets contain hundreds of thousands of candidates, so both quantum and classical kernels use a Nystr\"om approximation \citep{williams2001nystrom}. Following this practice, we compare each quantum kernel with an RBF kernel in the same pipeline, with classical fusion heads and with the seed variability of these heads. In our study, the bandwidth is tuned neither for the quantum kernels nor for the RBF control: the angle feature map applies a fixed rescaling to its inputs, amplitude encoding normalises them, and the RBF kernel uses a fixed heuristic width.

Several similarities can be combined through multiple-kernel learning \citep{gonen2011mkl}. Quantum versions combine quantum and classical kernels through learned weights \citep{ghukasyan2023qcmkl}, and quantum multi-view kernels apply one kernel per view \citep{li2025multiview}. In our setting, the views are two sequencing technologies, which the companion paper \citep{lazaro2026latefusion} and joint deep-learning callers \citep{gambardella2025joint} fuse with classical models.

\subsection{From simulation to hardware}\label{sec:rw-hardware}
Most QML results are obtained with exact state-vector simulation, and three steps separate them from a device. With a finite number of shots, expectation values and kernel entries become estimates, and the number of shots needed to resolve concentrated kernels can grow exponentially with the number of qubits \citep{thanasilp2024concentration,wang2021nisqkernels}. Noise models then show that hardware noise flattens training landscapes \citep{wang2021nibp} and can degrade kernel machines until their predictions become uninformative \citep{heyraud2022noisykernels}. Finally, devices add effects that a noise model does not fully capture. Large accuracy gaps have been reported between noise-free simulation and IBM devices on small image tasks, and training with injected noise closed them only in part \citep{wang2022quantumnat}. \citet{rehm2024precise} ran a quantum generative model, trained without noise, on an IBM device. The accuracy on the device was worse than a simulation with the device's own noise model predicted, and the authors point to swap gates added during transpilation as a possible cause. In the same study, training with noise made the model more robust than adding noise only at inference. Error rates also drift between calibrations, so a noise model is only a snapshot of the processor \citep{proctor2020drift}. \citet{rehm2024precise} saw this during training on a device, when a calibration change sharply increased the readout error of one qubit.

Following one model through these steps needs a device and an emulator that can describe it. QMIO, at the Galicia Supercomputing Center (CESGA), places a 32-qubit superconducting processor, an HPC cluster and a quantum emulator in the same data centre \citep{cacheiro2025qmio}. Its qubits and gates are recalibrated every weekday, and the full system is benchmarked once a week. The authors note that the properties of superconducting processors drift, and that the fidelity of QMIO varies with events in the building, such as nearby civil works or visits to the data floor \citep{cacheiro2025qmio}. For emulation, CUNQA runs virtual quantum processing units as processes on HPC nodes \citep{vazquez2025cunqa}. In its mode without communication between units, independent circuits are distributed across them, which suits the many circuits of shot-based training. Each unit can be given a description of a device, with its coupling map, native gates and noise properties, from which a noise model is built.

Hardware demonstrations of QML exist \citep{havlicek2019feature,peters2021highdim,mari2020transfer,azevedo2022breast}, but typically with few features and without following the same model through all of these steps. In this study, the same VQC head goes through every step: finite shots and a calibrated noise model on CUNQA, then execution on QMIO. The noise model built from the calibration in force during the execution gives the expected behaviour on the device.

\subsection{Quantum machine learning in genomics and the gap addressed}\label{sec:rw-gap}
Reviews of quantum computing for biology agree that genomic applications remain at the proof-of-concept stage \citep{outeiral2021wires,marchetti2022bib,nalecz2024mapping}. More optimistic accounts see a role for hybrid quantum-classical workflows in precision medicine \citep{nassir2025precision}. \citet{maurizio2025genomics} take a critical view: no QML speed-up has been observed on real-world data; a practical advantage would need models that train at scale, resist classical simulation, beat the best classical models on real data and load data efficiently. Their analysis assumes ideal execution and leaves hardware noise aside. The few supervised studies on biological sequences work with small or heavily reduced inputs and do not build on an existing genomic tool \citep{li2018tfbinding,kathuria2020genomic}. None of these studies places a quantum model inside an existing genomic pipeline. The contributions listed in Section~\ref{sec:intro} address this gap, for one caller and one quantum computer.

%% file: sections/03_methods.tex
\section{Materials and Methods}

\subsection{Study design and data}\label{sec:methods-design}
\begin{figure}[tb]
  \centering
  \includegraphics[width=\linewidth]{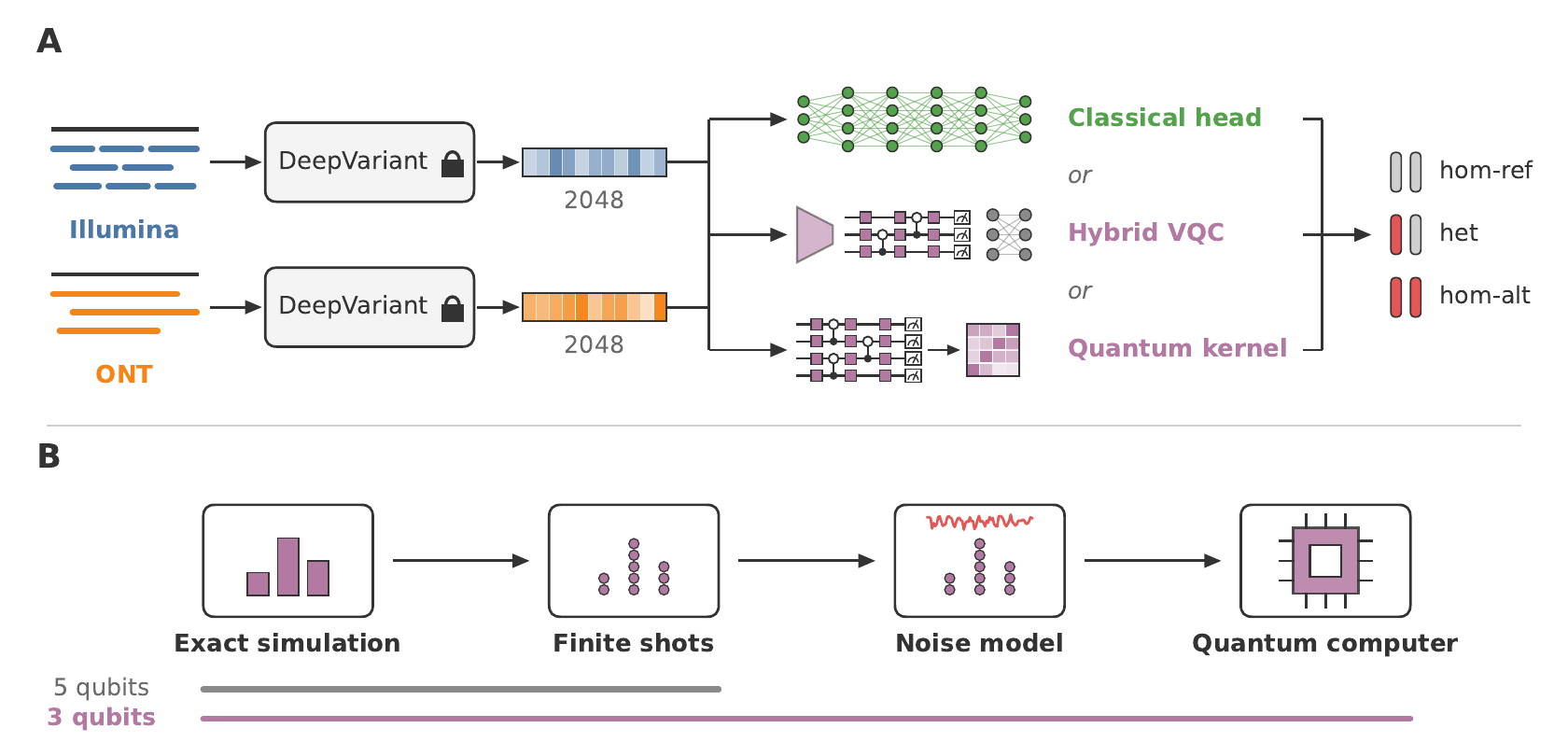}
  \caption{\textbf{Study design.} (A) DeepVariant processes Illumina and ONT data unchanged. Its 2048-dimensional internal representation of each candidate is passed to three families of classification heads: classical heads, hybrid variational quantum classifiers (hybrid VQCs) and quantum kernels. The heads are alternatives: each is trained and evaluated on its own, and they are compared, not combined. Every head predicts one of three genotype classes: hom-ref, het or hom-alt. The hybrid VQCs receive one technology, the quantum kernels both, and the classical heads one or both (Table~\ref{tab:heads}). (B) Execution regimes of the hybrid VQCs: exact simulation, finite shots, a noise model built from the calibration of the device, and the QMIO quantum computer. The 5-qubit classifier is taken up to finite shots; the 3-qubit classifier is taken to the quantum computer.}
  \label{fig:design}
\end{figure}

The study rests on one design principle. DeepVariant is used unchanged as a feature extractor, and every model that we compare is a classification head on the representation that it produces. All heads are trained on the same candidates, selected on the same validation data and evaluated on the same test candidates. A difference between two heads can then be attributed to what happens after the representation. Figure~\ref{fig:design} shows the design.

\paragraph{Representations and task.} We use the Genome in a Bottle (GIAB) samples HG002--HG005, chromosomes 20 and 21, with Illumina and ONT data downsampled to a coverage of 40$\times$ (about 40 reads over each position). The data, the DeepVariant processing and the construction of the datasets follow the companion paper \citep{lazaro2026latefusion}. Each technology is processed by its own, unmodified DeepVariant model. For every candidate, we store the 2048-dimensional internal representation and the genotype label derived from the GIAB truth set. The task is the three-class formulation of DeepVariant: homozygous reference (hom-ref, no variant on either copy of the chromosome), heterozygous (het, a variant on one copy) or homozygous alternate (hom-alt, a variant on both copies). All evaluations are offline: the heads classify the candidates that DeepVariant has already generated, and no variant calls are produced.

\paragraph{Multimodal datasets and views.} The two technologies are joined at the locus level, keeping the loci with at most one candidate per technology. Each candidate then belongs to one availability group: Illumina only, ONT only, or both. Results are reported in two views. The Illumina view contains every candidate that has an Illumina representation, and the ONT view every candidate that has an ONT representation; candidates available in both technologies belong to both views. Unimodal heads are trained and evaluated on the view of their technology. Multimodal heads are trained on all three groups and evaluated on each view. Within a view, all models are therefore scored on the same candidates.

\paragraph{Split.} HG002 and HG003 are used for training, HG004 chromosome 21 for validation and model selection, and HG004 chromosome 20 as an internal test set, as in the companion paper. Its results are not reported here: HG005, the held-out individual, is the only test set reported. The training set contains \NTrainIll{} candidates in the Illumina view and \NTrainOnt{} in the ONT view, \NTrainAll{} in total. The HG005 test set contains \NIll{} candidates in the Illumina view and \NOnt{} in the ONT view. An earlier exploratory phase, used to choose the quantum configurations, worked on HG003 chromosome 20 alone and is described at the end of Section~\ref{sec:methods-heads}.

\subsection{Classification heads}\label{sec:methods-heads}
Three families of heads receive the DeepVariant representation (Table~\ref{tab:heads}). The classical heads define what a head can achieve with the full representation. The two quantum families are established designs, placed on the same representation: a variational circuit trained as a classifier, and a quantum kernel used by a classical support-vector machine. We describe the classical heads first, because the quantum heads are judged against them.

\begin{table}[htbp]
\centering
\footnotesize
\caption{Classification heads. Input: the 2048-dimensional representations that the head receives, from one technology or from both. Red.: dimension of the autoencoder latent vector, when a reduction is used. Param.: trainable parameters, which exclude the frozen autoencoder. The kernels have no trainable parameters; their classifier is a support-vector machine. GW: the kernel is also evaluated in its groupwise variant. The last column gives the label used in Figure~\ref{fig:attribution} (Section~\ref{sec:res}).}
\label{tab:heads}
\setlength{\tabcolsep}{4pt}
\begin{tabularx}{\textwidth}{@{}>{\raggedright\arraybackslash}p{0.255\textwidth} >{\raggedright\arraybackslash}X c >{\raggedright\arraybackslash}p{0.135\textwidth} c >{\raggedright\arraybackslash}p{0.235\textwidth}@{}}
\toprule
\textbf{Head} & \textbf{Input} & \textbf{Red.} & \textbf{Encoding, qubits} & \textbf{Param.} & \textbf{Label in Figure~\ref{fig:attribution}} \\
\midrule
Unimodal MLP & One technology & -- & -- & $\ParamUniMLP$ & Classical head \\
Hybrid-S & Both, with flags & -- & -- & $\ParamHybS$ & Classical head (simple) \\
Hybrid-G & Both, with flags & -- & -- & $\ParamHybG$ & Classical head (groupwise) \\
RBF Concat Full (GW) & Both, concatenated & -- & -- & -- & Classical kernel \\
\midrule
VQC AE32-Amp & One technology & 32 & Amplitude, 5 & \ParamTotAEthirtytwo{} & Hybrid VQC, 5 qubits \\
VQC AE8-Amp & One technology & 8 & Amplitude, 3 & \ParamTotAEeight{} & Hybrid VQC, 3 qubits \\
\midrule
QK Concat Full-Amp (GW) & Both, concatenated & -- & Amplitude, 12 & -- & Quantum kernel, 12 qubits \\
QK Dual AE32-Amp (GW) & Both, one kernel each & 32 & Amplitude, 5+5 & -- & Quantum kernel, 5 qubits \\
QK Fused AE8-Angle (GW) & Both, averaged & 8 & Angle, 8 & -- & Quantum kernel, 8 qubits \\
\bottomrule
\end{tabularx}
\end{table}

\paragraph{Classical reference heads.}\label{sec:methods-classical} The classical references are taken from the companion paper \citep{lazaro2026latefusion}. The Unimodal MLP receives the 2048-dimensional representation of one technology. Hybrid-S and Hybrid-G receive the two representations concatenated, together with two flags that mark which technologies are available. All three are multilayer perceptrons (MLPs) with two hidden layers of 512 units and a dropout rate of 0.1. Hybrid-S has one output layer; Hybrid-G has a separate output layer for each availability group. They are trained for 10 epochs with the AdamW optimiser, a learning rate of $3\times10^{-4}$, a weight decay of $5\times10^{-4}$ and a batch size of 2,048, and each is trained with five random seeds. The DeepVariant reference is the genotype that DeepVariant itself predicts for the same candidates.

\paragraph{Hybrid variational quantum classifiers.}\label{sec:methods-vqc} Each VQC head is a hybrid quantum--classical model. It receives the representation of one technology and has three stages, of which only the second is quantum (Supplementary Figure~\ref{fig:supp-vqc-diagram}). For brevity, we refer to the whole head as a VQC. First, the encoder of an autoencoder reduces the 2048-dimensional representation to a latent vector of dimension $d$. The autoencoder has one hidden layer of 512 units in the encoder and in the decoder. It is fitted beforehand on about \AEFitRows{} candidates of the training set, one autoencoder per technology and per latent dimension $d$, to minimise the reconstruction error only; it never sees the genotype labels. The encoder is then frozen. Second, the latent vector is normalised to unit norm and encoded in the amplitudes of an $n$-qubit state, with $n=\log_2 d$. The state is processed by three StronglyEntanglingLayers, each applying a general single-qubit rotation with three angles to every qubit, followed by a ring of CNOT gates \citep{schuld2020classifiers}. The Pauli-$Z$ expectation value of each qubit is measured. Third, an MLP with one hidden layer of 16 units and a dropout rate of 0.1 maps the $n$ expectation values to the three genotype classes.

Two configurations are studied. VQC AE32-Amp reduces the representation to 32 dimensions and encodes it on 5 qubits. VQC AE8-Amp reduces it to 8 dimensions and encodes it on 3 qubits. The reduction is what makes the circuit small, and it is part of the head: the classical references receive 2048 values, whereas the circuit receives 32 or 8, and the output MLP only 5 or 3 expectation values. A difference between a VQC head and the Unimodal MLP can therefore come from the compression as well as from the circuit. We do not train a classical head on the latent vector, which would separate the two. Comparing the two VQC configurations, which differ only in $d$, shows the effect of the compression.

Amplitude encoding keeps the number of qubits logarithmic in $d$, at the price of a deep circuit for state preparation. Transpiled to the native gates of QMIO, the 3-qubit circuit has a depth of \DepthAEeightQMIO{} and the 5-qubit circuit a depth of \DepthAEthirtytwoRef{} (Supplementary Table~\ref{tab:supp-circuits}). The heads have few trainable parameters: \ParamCircAEthirtytwo{} in the circuit and \ParamPostAEthirtytwo{} in the MLP for AE32-Amp, and \ParamCircAEeight{} and \ParamPostAEeight{} for AE8-Amp. The frozen encoder adds about $\ParamEncoder$ fixed weights.

Training follows the classical heads where possible: AdamW with a learning rate of $3\times10^{-4}$ and a weight decay of $5\times10^{-4}$, 10 epochs, and a cross-entropy loss without class weights. The batch size is 128 instead of 2,048; this value was fixed in the exploratory phase and was not tuned further. No learning-rate schedule and no gradient clipping are used. The checkpoint with the highest validation macro-F1 on HG004 chromosome 21 is retained. Each configuration is trained once, with a fixed seed. The models are implemented in PennyLane \citep{bergholm2022pennylane} on top of PyTorch~\citep{PyTorch}.

\paragraph{Quantum kernels.}\label{sec:methods-kernels} The quantum kernels are fidelity kernels, $K(x_i,x_j)=|\langle\varphi(x_i)|\varphi(x_j)\rangle|^2$, where the feature map $|\varphi(x)\rangle$ is an amplitude or angle encoding followed by a ladder of CNOT gates \citep{schuld2019hilbert,havlicek2019feature}. A kernel has no trainable parameters; the learning is done by a classical support-vector machine. Unlike the VQC heads, the kernels combine the two technologies, and the three families differ in where they do so. In QK Fused AE8-Angle, the technologies are combined before the kernel. The 8-dimensional autoencoder vectors of the available technologies are averaged, rescaled to $(-\pi,\pi)$ with $\pi\tanh(x/\pi)$ and encoded as rotation angles on 8 qubits. The reduction is applied to each technology separately, so that the autoencoder takes no part in the fusion. In QK Concat Full-Amp, the kernel itself performs the fusion. The two 2048-dimensional representations are concatenated, with zeros for a missing technology, and the 4096-dimensional vector is encoded in amplitudes on 12 qubits ($2^{12}=4096$), without reduction; a kernel can afford this size because no circuit is trained. In QK Dual AE32-Amp, the technologies are combined after the kernel, as in multiple-kernel learning \citep{gonen2011mkl}. Each technology has its own 5-qubit kernel on its 32-dimensional autoencoder vector, and the two kernel matrices are added; a missing technology contributes zero (Supplementary Section~\ref{sec:supp-kernels}).

Every kernel is evaluated with and without a groupwise (GW) construction. In the groupwise variant, the kernel between candidates of different availability groups is set to zero. The kernel matrix is then block-diagonal over the groups, which is equivalent to one support-vector machine per group and mirrors the separate output layers of Hybrid-G.

These feature maps have a property that matters for the attribution. The CNOT ladder does not depend on the input, so it cancels in the fidelity, and the kernel is fixed by the encoding alone. With amplitude encoding it is the squared cosine similarity of the two input vectors. With angle encoding it is $\prod_k \cos^2\!\big((x_{i,k}-x_{j,k})/2\big)$. Both can be written in closed form (Supplementary Section~\ref{sec:supp-kernels}). We keep the three kernels as they were designed, because they are the kernels that a quantum processor would estimate from overlap measurements, but none of them is hard to compute classically. A variant of the fused kernel that repeats the feature map three times, in which the ladders do not cancel, is reported in Supplementary Table~\ref{tab:supp-kernels}.

With \NTrainAll{} training candidates, the full kernel matrix is not tractable. We use a Nystr\"om approximation \citep{williams2001nystrom} followed by a linear support-vector machine, with \NysGWMin{} or \NysGWMax{} components per availability group in the groupwise kernels and \NysSimpleMin{} or \NysSimpleMax{} in total in the others. The landmarks are drawn from the training set by stratified sampling over availability group and genotype label, with the seed of the run. The fidelities are computed from exact statevectors, without shots or noise. The regularisation parameter $C$ is chosen from $\{\KernelCGrid\}$ on HG004 chromosome 21. The classical control, RBF Concat Full, is a Gaussian kernel on the same concatenated 4096-dimensional vector as QK Concat Full-Amp, trained with the same Nystr\"om and linear support-vector pipeline, with and without the groupwise construction. Its width is fixed by a heuristic, $\gamma = 1/(D\,\sigma^2)$, where $D$ is the input dimension and $\sigma^2$ the variance of the inputs. The bandwidth is tuned neither for the quantum kernels nor for the control.

\paragraph{Choice of configurations.}\label{sec:methods-exploratory} The quantum configurations were chosen in an exploratory phase on HG003 chromosome 20, before the scaled study. The chromosome was split into contiguous blocks of 1-Mb windows for training, validation and test, with a buffer window between blocks. The first VQC encoded the full representation in amplitudes on 11 qubits. It was competitive, but it was the slowest configuration to simulate, so we tested reductions to 8 and 32 dimensions. Principal components had to be rescaled before angle encoding and trained more slowly than autoencoder vectors, which needed no rescaling; autoencoders were adopted for every reduced configuration. Angle encoding uses one rotation per qubit but one qubit per input, 8 qubits for 8 values against 3 with amplitude encoding. Three entangling layers were kept as a compromise between accuracy and simulation cost. Data re-uploading \citep{perezsalinas2020reuploading} gave no improvement in preliminary runs and was not pursued. VQC AE32-Amp was carried forward as the best trade-off between accuracy and circuit size, and VQC AE8-Amp as the smallest circuit, intended for execution on QMIO. For the kernels, the three ways of combining the technologies reached a similar level, and the groupwise construction gave small gains in most configurations. This phase used exact kernel matrices, whose memory cost motivated the Nystr\"om approximation of the scaled study.

The scaled study reuses these designs and training settings unchanged. Only the autoencoders were fitted again, on the HG002 and HG003 training set. The two phases differ in the individual, the split, the autoencoders and the construction of the kernels, so their numbers are not comparable (Supplementary Section~\ref{sec:supp-hg003}).

\subsection{From simulation to hardware}\label{sec:methods-regimes}
The heads above are defined in exact simulation. To answer RQ3, the VQC heads are followed through four execution regimes of increasing realism (Table~\ref{tab:regimes} and Figure~\ref{fig:design}B). Each regime introduces one new effect with respect to the previous one: a finite number of shots, a noise model of the device, and the device itself. The quantum kernels are evaluated in exact simulation only. Of the two VQC configurations, only the 3-qubit one is taken beyond finite shots.

\paragraph{R0, exact simulation.} The ideal reference: exact statevector simulation, analytic expectation values and adjoint gradients \citep{jones2020adjoint}. Illumina models were trained with PennyLane \texttt{lightning.qubit} and ONT models with a PennyLane device backed by CUNQA in exact mode.

\paragraph{R1, finite shots.} Adjoint gradients are replaced by the parameter-shift rule \citep{mitarai2018qcl,schuld2019gradients}, and expectation values are estimated from 10,000 shots in both training and evaluation. Circuits run on virtual QPUs of CUNQA (version 3.2.0), with the Aer simulator in ideal mode. Each model used between \VQPUPSAEthirtytwoIll{} and \VQPUPSAEthirtytwoOnt{} virtual QPUs (Table~\ref{tab:cost}).

\paragraph{R2, noise model.} As R1, with the FakeQMIO noise model, which is created from a calibration file of QMIO and used by CUNQA to perform noisy executions. It includes thermal relaxation, gate errors and readout errors. The first model was trained with the calibration of 14 October 2026. For Protocols~2 and~3 (see R3), the model was trained again with the calibrations of 16 and 30 November 2026. Circuits are transpiled to the native basis (\texttt{sx}, \texttt{rz}, \texttt{ecr}) with the fixed physical layout [21, 20, 24].

\paragraph{R3, quantum computer.} Inference on QMIO \citep{cacheiro2025qmio} with models trained in R2. No training is done on the device. Every run used the same \NSub{} candidates of the HG005 test set in the Illumina view, drawn by stratified sampling over availability group and label with a fixed seed, and \QMIOShots{} shots per circuit. The model was taken to the device with \NAttemptsWord{} versions of the same protocol, Protocols~1 to~3 (Table~\ref{tab:attempts}). Two calibrations matter in each protocol: the \emph{training calibration}, from which the noise model used in training was built, and the \emph{run calibration}, in force on the day of the run on QMIO. Because QMIO is recalibrated every weekday, the two are never the same calibration; the protocols differ in how close they are.

\begin{itemize}
    \item In \textbf{Protocol~1}, the model trained with the calibration of 14 October was run on 20 October on the physical qubits \QMIOQubits{}, chosen from the calibration in force that day; the transpiled circuit has a depth of \DepthAEeightQMIO{} and \ECRAEeightQMIO{} two-qubit gates.
    \item In \textbf{Protocol~2}, the model trained with the calibration of 16 November was run on 19 November, when its training ended, on the qubits of its training, \AttTrainQubitsTwo{}.
    \item In \textbf{Protocol~3}, the model trained with the calibration of 30 November was run on 2 and 3 December, again when its training ended and on the qubits of its training; the model trained in R1, without noise, was run in the same session as a control. Each of the two models was run five times, in alternation.
\end{itemize}

On the training layout the transpiled circuit has a depth of \DepthAEeightFake{} and \ECRAEeightFake{} two-qubit gates (Supplementary Table~\ref{tab:supp-circuits}). The protocol was tightened from one version to the next in view of the results; it was not fixed in advance.

\paragraph{Evaluation on the same subset.} To compare emulation and hardware on equal terms, the models were also evaluated on the same \NSub{} candidates with \QMIOShots{} shots: in ideal simulation, and with FakeQMIO for the calibration of the training and for the calibration in force during the runs on QMIO, with the qubits used on the device. In Protocol~3 each emulated evaluation was repeated with five seeds of the simulator, and the class, the class probabilities and the measured expectation values of every candidate were stored for all evaluations, including those on QMIO. No emulated evaluation of the subset is available for Protocol~2. The models trained without and with noise were also cross-evaluated on the full test set, each in ideal simulation and with FakeQMIO, for the calibrations of 14 October and 30 November.

The models of each regime are trained separately. Differences between regimes therefore combine the effect of the regime with the variability of training.

\begin{table}[htbp]
\centering
\footnotesize
\setlength{\tabcolsep}{3.5pt}
\caption{Execution regimes of the hybrid variational quantum classifiers. Each regime adds one effect to the previous one. R0 and R1 are run in both views, R2 and R3 in the Illumina view. R2 uses one model per calibration, with native transpilation. R3 is inference only, on \NSub{} candidates: the models trained in R2 and, in Protocol~3, the model trained in R1 as a control.}
\label{tab:regimes}
\begin{tabular}{@{}llclll@{}}
\toprule
\textbf{Regime} & \textbf{Gradients} & \textbf{Shots} & \textbf{Noise} & \textbf{Backend} & \textbf{Models} \\
\midrule
R0 exact & Adjoint & -- & None & \texttt{lightning.qubit}, CUNQA & AE32-Amp, AE8-Amp \\
R1 shots & Parameter-shift & 10,000 & None & CUNQA & AE32-Amp, AE8-Amp \\
R2 noise model & Parameter-shift & 10,000 & FakeQMIO & CUNQA & AE8-Amp \\
R3 quantum computer & None & \QMIOShots{} & Device & QMIO, via CUNQA & AE8-Amp \\
\bottomrule
\end{tabular}
\end{table}

\subsection{Evaluation}\label{sec:methods-eval}
The evaluation follows the three research questions.

\paragraph{RQ1: same representation.} Each VQC head is compared with the Unimodal MLP of the same technology and with DeepVariant, on the view of that technology. The three use the representation of one technology, so the comparison shows whether a quantum head reaches the accuracy of a classical head on that representation.

\paragraph{RQ2: attribution.} The quantum kernels use both technologies, so a comparison with unimodal models would mix the effect of the kernel with the effect of fusion. Each kernel is therefore compared with three classical references that also use both technologies: Hybrid-S and Hybrid-G, and the RBF control, which shares the input and the pipeline of the quantum kernels and differs only in the kernel. The unimodal models and DeepVariant, shown next to them, give the size of the gain that fusion brings.

\paragraph{RQ3: accuracy and cost on the path to hardware.} The VQC heads are compared across the regimes of Section~\ref{sec:methods-regimes} on the full test set. On the \NSub{}-candidate subset, emulation and QMIO are compared through the misclassified candidates, the macro-F1 and, for each true class, the share of candidates classified correctly. Cost is reported as measured in the runs: wall-clock training time per epoch, with the number of virtual QPUs where they are used; for the kernels, the time to compute the features and the time to fit the classifier, separately; and the time on QMIO. We also report the qubits, the depth and the two-qubit gates of the transpiled circuits. The times were taken on shared HPC resources and are indicative; they are not a benchmark.

\paragraph{Metrics and criterion.} We report macro-averaged F1 and, because most macro-F1 values at 40$\times$ differ only in the fourth decimal place, the number of misclassified candidates in each view. The text and the figures use the number of misclassified candidates; the macro-F1 values are given in Supplementary Table~\ref{tab:supp-metrics}. Classical heads are summarised by the median and range over five training seeds. The range is the minimum and the maximum over the seeds; it is not a confidence interval. Each quantum head is a single training run. We therefore describe a quantum result as equivalent to a classical head only when it falls within the range of that head's five seeds. This criterion is descriptive; it is not a statistical test.

%% file: sections/04_results.tex
\section{Results}
\label{sec:res}
All results refer to the held-out individual HG005 (chromosomes 20 and 21) at 40$\times$. Values are numbers of misclassified candidates per view, on the same candidates for all models. Classical heads are given as the median and range over five training seeds; quantum heads are single runs, except on the path to hardware, where repetitions are stated. The macro-F1 of every head is given in Supplementary Table~\ref{tab:supp-metrics}.

\subsection{RQ1: a VQC head reaches the classical range only when enough of the representation is retained}\label{sec:res-rq1}
\begin{figure}[tb]
  \centering
  \includegraphics[width=\linewidth]{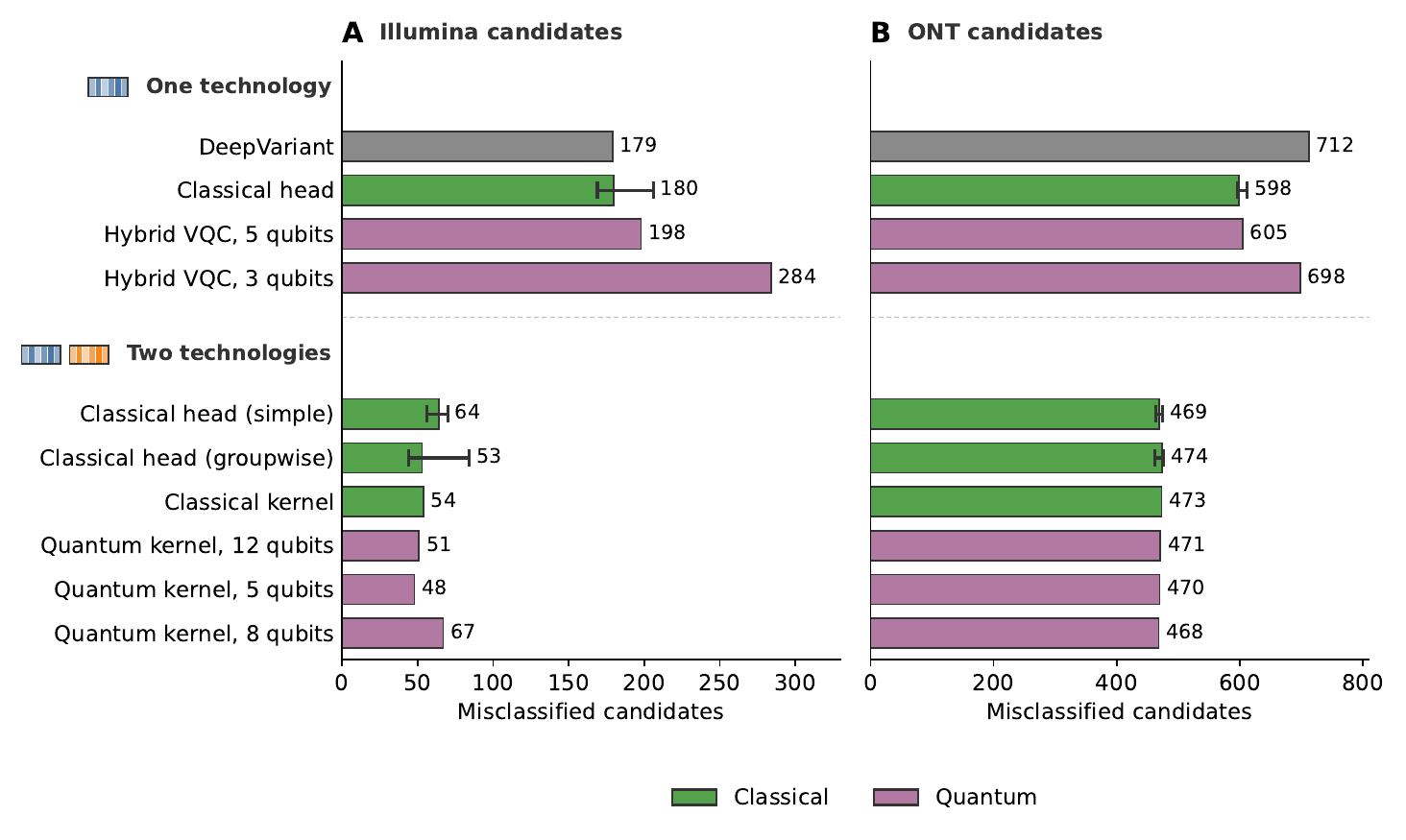}
  \caption{\textbf{Where the gain over DeepVariant comes from.} Misclassified candidates on HG005 chromosomes 20 and 21 at 40$\times$ (lower is better). (A) Illumina view. (B) ONT view. Upper group: heads that use one sequencing technology. Lower group: heads that combine both. Green: classical. Purple: quantum. Classical MLP heads, the only heads trained with several seeds, show the median and the range (minimum to maximum) over five training seeds \citep{lazaro2026latefusion}; these are ranges, not confidence intervals. DeepVariant is deterministic, and all other heads are single runs. The labels are those of Table~\ref{tab:heads}; the hybrid VQCs are shown in exact simulation (regime R0).}
  \label{fig:attribution}
\end{figure}

The upper group of Figure~\ref{fig:attribution} compares the two VQC heads with the Unimodal MLP and with DeepVariant. All four use one sequencing technology. The Unimodal MLP receives the full representation; the VQC heads receive it through the autoencoder (Section~\ref{sec:methods-heads}).

With 32 dimensions and 5 qubits, the VQC head reaches the classical range. In the Illumina view, VQC AE32-Amp misclassified \ErrAEthirtytwoIll{} of \NIll{} candidates. This falls within the range of the Unimodal MLP over five seeds (\ErrUniMinIll--\ErrUniMaxIll; median \ErrUniMedIll) and is close to DeepVariant (\ErrDVIll). In the ONT view, it misclassified \ErrAEthirtytwoOnt{} of \NOnt{} candidates, again within the classical range (\ErrUniMinOnt--\ErrUniMaxOnt) and below DeepVariant (\ErrDVOnt). It does not improve on the classical head in either view.

With 8 dimensions and 3 qubits, it does not reach that range. VQC AE8-Amp misclassified \ErrAEeightIll{} candidates in the Illumina view and \ErrAEeightOnt{} in the ONT view, above the classical range in both views and, in the Illumina view, above DeepVariant. This does not depend on one training run. Both configurations were trained again in the execution regimes of Section~\ref{sec:res-rq3} (Table~\ref{tab:emulation}). Every training of VQC AE8-Amp stays above the classical range, with \ErrAEeightPSIll{} and \ErrAEeightFakeIll{} errors in the Illumina view and \ErrAEeightPSOnt{} in the ONT view. The second training of VQC AE32-Amp stays within it, with \ErrAEthirtytwoPSIll{} and \ErrAEthirtytwoPSOnt{} errors.

The two VQCs share the ansatz, the classical post-processing and the training protocol. They differ in the dimension of the autoencoder vector and therefore in the number of qubits. The loss is thus associated with the compression of the representation. We cannot say how much of it is due to the autoencoder and how much to the smaller circuit, because no classical head was trained on the compressed vector. The answer to RQ1 is negative: a quantum head does not improve on a classical head with the same representation, and it matches it only when the representation is not compressed too far.

\subsection{RQ2: the gain over DeepVariant comes from the representation and from fusion, not from the quantum component}\label{sec:res-rq2}
The quantum kernels combine both technologies. The lower group of Figure~\ref{fig:attribution} therefore compares them with the classical multimodal heads and with the RBF control, which uses the same input and the same pipeline. All multimodal models made far fewer errors than DeepVariant and than the unimodal head. In the Illumina view, the groupwise quantum kernels misclassified between \ErrQKdualGWIll{} and \ErrQKfusedGWIll{} candidates, compared with \ErrDVIll{} for DeepVariant and a median of \ErrUniMedIll{} for the Unimodal MLP. In the ONT view, they misclassified between \ErrQKfusedGWOnt{} and \ErrQKconcatGWOnt{} candidates, compared with \ErrDVOnt{} and \ErrUniMedOnt{}.

The classical references reached the same level. Hybrid-G misclassified a median of \ErrHybGMedIll{} candidates in the Illumina view (range \ErrHybGMinIll--\ErrHybGMaxIll) and \ErrHybGMedOnt{} in the ONT view (\ErrHybGMinOnt--\ErrHybGMaxOnt). The RBF control misclassified \ErrRBFgwIll{} and \ErrRBFgwOnt{}. All groupwise quantum kernels fall within the seed range of Hybrid-G in both views.

Figure~\ref{fig:attribution} therefore shows two steps, and classical heads take both. The first is the representation. In the ONT view, a classical head trained on the DeepVariant representation already lowers the errors from \ErrDVOnt{} to a median of \ErrUniMedOnt{}; in the Illumina view it does not (\ErrDVIll{} and \ErrUniMedIll{}). The second is fusion. Adding the other technology lowers the errors from a median of \ErrUniMedIll{} to \ErrHybGMedIll{} in the Illumina view and from \ErrUniMedOnt{} to \ErrHybGMedOnt{} in the ONT view. Replacing the classical head by a quantum kernel on the same two representations changes the result by less than the seed variability of that head.

This agrees with the form of the kernels. The three quantum kernels of Figure~\ref{fig:attribution} are fixed by their encoding and can be written in closed form (Section~\ref{sec:methods-kernels}). Their agreement with the RBF control is an agreement between kernel functions on the same input.

Without the groupwise construction, the kernels differ somewhat more (Supplementary Table~\ref{tab:supp-kernels}). QK Concat Full-Amp misclassified \ErrQKconcatSimpleIll{} and \ErrQKconcatSimpleOnt{} candidates, and the RBF kernel on the same input \ErrRBFsimpleIll{} and \ErrRBFsimpleOnt{}. The ranges of Hybrid-S are \ErrHybSMinIll--\ErrHybSMaxIll{} and \ErrHybSMinOnt--\ErrHybSMaxOnt. The first kernel is below these ranges in both views; the second is inside the range in the Illumina view and above it in the ONT view. Each kernel is a single run and neither tunes a bandwidth, so we do not read a systematic difference into these numbers. In any case it would be a difference between two kernel functions that can both be computed classically.

\subsection{RQ3: the path to hardware}\label{sec:res-rq3}
We now follow the VQC heads through the execution regimes of Section~\ref{sec:methods-regimes}: first the accuracy at each step, then the cost.

\paragraph{Compression to an executable circuit.} The first step is taken before any execution. Transpiled to the native gates of QMIO, the 5-qubit circuit has a depth of \DepthAEthirtytwoRef{} and \ECRAEthirtytwoRef{} two-qubit gates, and the 3-qubit circuit a depth of \DepthAEeightQMIO{} and \ECRAEeightQMIO{} (Supplementary Table~\ref{tab:supp-circuits}). Only the 3-qubit configuration was taken to the noise model and to the device. As shown in Section~\ref{sec:res-rq1}, reaching this size already costs accuracy: in exact simulation, the 3-qubit head made \ErrAEeightIll{} errors in the Illumina view, against \ErrAEthirtytwoIll{} for the 5-qubit head. This loss occurs before any noise is introduced.

\paragraph{Finite shots.} Table~\ref{tab:emulation} follows the VQC heads through the emulated regimes. Training with the parameter-shift rule and 10,000 shots (R1) caused no appreciable loss. VQC AE32-Amp misclassified \ErrAEthirtytwoPSIll{} candidates in the Illumina view and \ErrAEthirtytwoPSOnt{} in the ONT view, compared with \ErrAEthirtytwoIll{} and \ErrAEthirtytwoOnt{} in exact simulation; both remain within the classical range. VQC AE8-Amp made fewer errors in R1 than in R0 (\ErrAEeightPSIll{} versus \ErrAEeightIll{} in the Illumina view). Because the regimes are trained separately, this difference reflects training variability and shows its order of magnitude.

\begin{table}[htbp]
\centering
\small
\caption{Misclassified candidates of the VQC heads in the emulated regimes, on the full HG005 test set at 40$\times$. Each regime is a separately trained model. A dash marks a regime that was not run.}
\label{tab:emulation}
\begin{tabular}{llccc}
\toprule
\textbf{View} & \textbf{Head} & \textbf{R0 exact} & \textbf{R1 shots} & \textbf{R2 noise model} \\
\midrule
\input{tables/tab_regimes_rows.tex} 
\bottomrule
\end{tabular}
\end{table}

\begin{figure}[tb]
  \centering
  \includegraphics[width=0.78\linewidth]{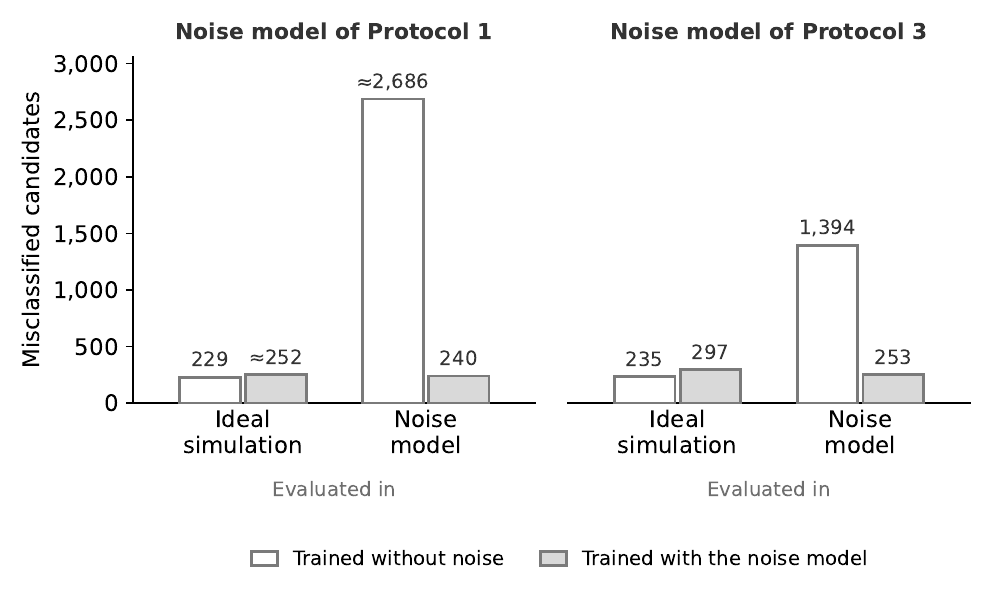}
  \caption{\textbf{In emulation, training with the noise model removes the loss.} Misclassified candidates of VQC AE8-Amp on the full HG005 test set (Illumina view, \NIll{} candidates, 10,000 shots), in ideal simulation and with the FakeQMIO noise model. Open bars: model trained without noise. Filled bars: model trained with the noise model of the panel. Each panel uses the noise model of one protocol (Table~\ref{tab:attempts}). The model trained without noise is the same in both panels; its two ideal evaluations differ only in the sampling of the shots. Values marked with $\approx$ are recovered from an accuracy rounded to five decimals.}
  \label{fig:emulation}
\end{figure}

\paragraph{Simulated noise.} The model trained with the FakeQMIO noise model (R2) misclassified \ErrAEeightFakeIll{} candidates in the Illumina view, compared with \ErrAEeightPSIll{} in R1. A second model, trained later with the noise model of another calibration, misclassified \ErrXWTrFakeEvFake{}. These two noise models are the ones used in Protocols~1 and~3 below. The noise model is harmless, however, only for a model that was trained with it (Figure~\ref{fig:emulation}). The model trained without noise, when evaluated with the noise model, misclassified about \ErrXTrIdealEvFake{} candidates with the first and \ErrXWTrIdealEvFake{} with the second, instead of \ErrXTrIdealEvIdeal{} and \ErrXWTrIdealEvIdeal{} in ideal simulation. The size of the loss therefore depends on the calibration. Its composition also changes. With both noise models false positives rose (from \FPXTrIdealEvIdeal{} to \FPXTrIdealEvFake{} and from \FPXWTrIdealEvIdeal{} to \FPXWTrIdealEvFake{}) and false negatives fell (to \FNXTrIdealEvFake{} and \FNXWTrIdealEvFake{}). The remaining errors are confusions between the two variant classes: about \GenoXTrIdealEvFake{} (\GenoPctXTrIdealEvFake\%) with the first noise model and \GenoXWTrIdealEvFake{} (\GenoPctXWTrIdealEvFake\%) with the second. The models trained with the noise model were stable in both conditions: \ErrXTrFakeEvFake{} and \ErrXWTrFakeEvFake{} errors with noise, and about \ErrXTrFakeEvIdeal{} and \ErrXWTrFakeEvIdeal{} without. Robustness to simulated noise is therefore obtained by training, not by the circuit itself. Supplementary Table~\ref{tab:crosseval} gives all values.

\begin{figure}[tb]
  \centering
  \includegraphics[width=\linewidth]{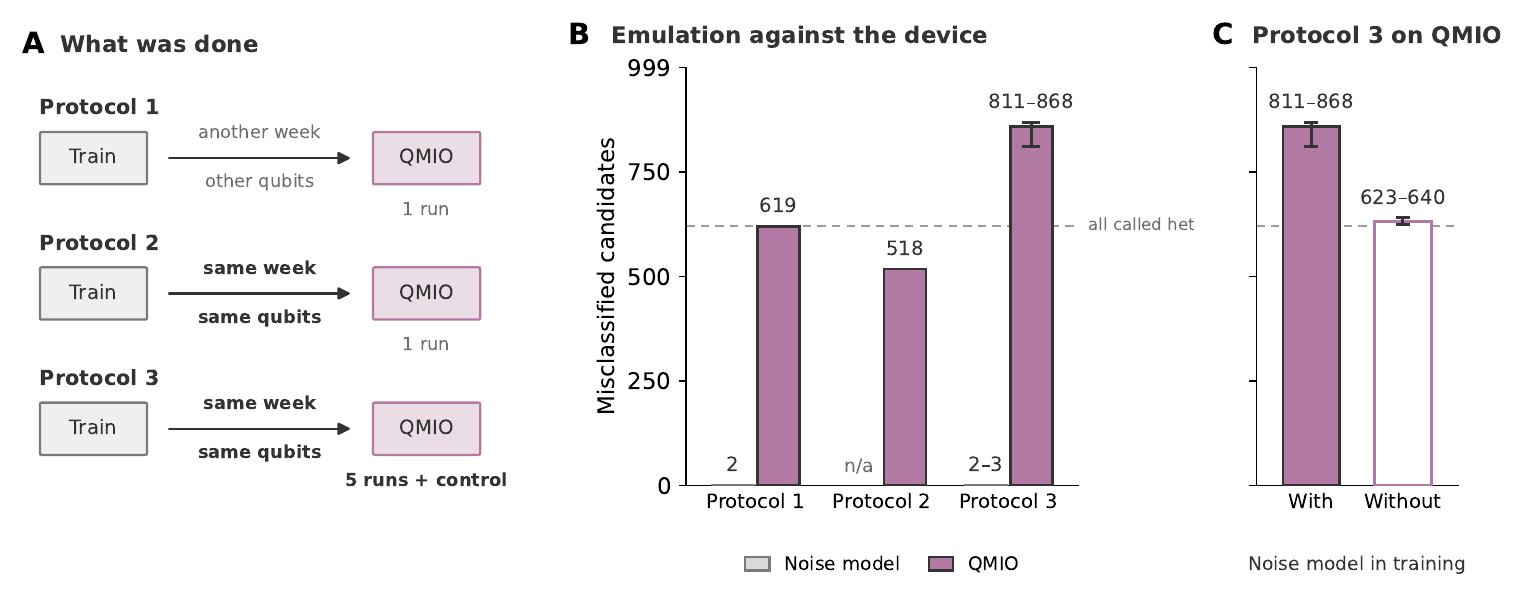}
  \caption{\textbf{On the quantum computer, the noise model does not anticipate the result.} VQC AE8-Amp (3 qubits) on a subset of \NSub{} HG005 candidates, Illumina view, \QMIOShots{} shots. (A) The \NAttemptsWord{} protocols. Train: training with the noise model. Bold: what the protocol controls. Control: the model trained without noise, run in the same session. (B) Misclassified candidates of the model trained with the noise model, in emulation with the noise model of the calibration in force during the runs and on QMIO; n/a: not evaluated. The noise-model bars (\ErrAttOneTrFakeEvFakeCalQ{} and \ErrAttThreeTrFakeEvFakeCalQMin--\ErrAttThreeTrFakeEvFakeCalQMax{} misclassified candidates) are too short to be visible at this scale; their values are printed. (C) Protocol~3 on QMIO: the model trained with the noise model and the model trained without it. Several runs: bar at the median, line from the minimum to the maximum, range above the bar. Dashed line: errors if every candidate were assigned to the heterozygous class.}
  \label{fig:hardware}
\end{figure}

\paragraph{Execution on QMIO.} The 3-qubit model was taken to QMIO with \NAttemptsWord{} versions of the same protocol, each stricter than the one before: train with the noise model, then run on the device. We call them Protocols~1 to~3 (Table~\ref{tab:attempts}, Figure~\ref{fig:hardware}A). All of them used the same \NSub{} candidates and \QMIOShots{} shots. In Protocol~1, the model had been trained with the noise model of one calibration and was run under a calibration taken six days later, on other physical qubits. In Protocol~2, a newly trained model was run in the calibration week of its training, on the qubits used in training. Protocol~3 repeated Protocol~2 with another newly trained model, which was run five times, and added a control: the model trained without noise, run five times in the same session. For Protocol~3 the emulated evaluations were repeated with five seeds and the output of every circuit was stored. The protocol was not fixed in advance: it was tightened after each result.

\begin{table}[htbp]
\centering
\small
\caption{The \NAttemptsWord{} protocols used to run VQC AE8-Amp on QMIO, on the subset of \NSub{} HG005 candidates (Illumina view, \QMIOShots{} shots). Trained: with the FakeQMIO noise model or in ideal simulation (the control of Protocol~3). Training calibration: QMIO calibration from which the noise model of the training was built. Qubits: physical qubits of the runs. $^{a}$The model was trained with the layout \AttTrainQubitsOne{}. Noise model: misclassified candidates in emulation, with FakeQMIO built from the calibration in force during the runs. Several runs: median and range. A dash: not applicable or not evaluated.}
\label{tab:attempts}
\footnotesize
\setlength{\tabcolsep}{2.5pt}
\begin{tabular}{clccccccc}
\toprule
 & & \textbf{Training} & \textbf{Runs on} & & & \textbf{Noise model} & \multicolumn{2}{c}{\textbf{QMIO}} \\
\cmidrule(lr){8-9}
\textbf{Protocol} & \textbf{Trained} & \textbf{calibration} & \textbf{QMIO} & \textbf{Qubits} & \textbf{Runs} & \textbf{errors} & \textbf{Errors} & \textbf{Macro-F1} \\
\midrule
\input{tables/tab_attempts_rows.tex} 
\bottomrule
\end{tabular}
\end{table}

Emulation gave the same answer each time (Figure~\ref{fig:hardware}B). With the noise model built from the calibration in force during the runs, the model trained with noise misclassified \ErrAttOneTrFakeEvFakeCalQ{} candidates in Protocol~1 and between \ErrAttThreeTrFakeEvFakeCalQMin{} and \ErrAttThreeTrFakeEvFakeCalQMax{} in Protocol~3; no emulated evaluation of the subset is available for Protocol~2. DeepVariant misclassified \ErrSubDV{} of the same candidates. On QMIO, the model misclassified \ErrAttOneTrFakeEvQMIO{} candidates in Protocol~1 (macro-F1 \MacroFAttOneTrFakeEvQMIO{}), \ErrAttTwoTrFakeEvQMIO{} in Protocol~2 (\MacroFAttTwoTrFakeEvQMIO{}) and between \ErrAttThreeTrFakeEvQMIOMin{} and \ErrAttThreeTrFakeEvQMIOMax{} in Protocol~3 (\MacroFAttThreeTrFakeEvQMIOMin{}--\MacroFAttThreeTrFakeEvQMIOMax{}). Assigning every candidate to the heterozygous class, the most frequent one, would misclassify \ErrAllHetSub{}; in Protocol~3 the model therefore did worse than this trivial classifier. The noise model did not anticipate the behaviour of the device with any protocol, and the strictest protocol gave the worst result.

In Protocol~3, the model trained without noise made fewer errors on QMIO than the model trained with the noise model: between \ErrAttThreeTrIdealEvQMIOMin{} and \ErrAttThreeTrIdealEvQMIOMax{} (macro-F1 \MacroFAttThreeTrIdealEvQMIOMin{}--\MacroFAttThreeTrIdealEvQMIOMax{}; Figure~\ref{fig:hardware}C). In emulation with the same calibration it made between \ErrAttThreeTrIdealEvFakeCalQMin{} and \ErrAttThreeTrIdealEvFakeCalQMax{}. In this session, training with the noise model did not bring the model closer to the device.

The runs of one session agree with each other. Between two runs of Protocol~3, \AgreeAttThreeTrFakeEvQMIOMin--\AgreeAttThreeTrFakeEvQMIOMax\% of the candidates received the same class with the model trained with noise, and \AgreeAttThreeTrIdealEvQMIOMin--\AgreeAttThreeTrIdealEvQMIOMax\% with the model trained without it. Between two emulated evaluations with different seeds, the agreement is at least \AgreeAttThreeTrFakeEvFakeCalQMin\% and \AgreeAttThreeTrIdealEvFakeCalQMin\%. The errors on QMIO are not spread evenly across classes either, and their pattern differs between protocols (Supplementary Figure~\ref{fig:supp-confusion}). In Protocol~1, and with the control of Protocol~3, the model assigned most candidates to the heterozygous class (\PredHetAttOneTrFakeEvQMIO{} and \PredHetAttThreeTrIdealEvQMIO{} of \NSub{}). In Protocol~2, \CmHomRefAsHomAltAttTwoTrFakeEvQMIO{} of the \NHomRefSub{} hom-ref candidates were classified as hom-alt. In Protocol~3, the model trained with noise classified \CmHomAltAsHomAltAttThreeTrFakeEvQMIO{} of the \NHomAltSub{} hom-alt candidates correctly (median of the five runs).

These results have limits. Protocols~1 and~2 are single runs. A different model was trained with the noise model for each protocol, so the differences between protocols combine the device, its calibration and the training, and cannot be assigned to one of them. We report the results as observed and do not analyse their cause. Each protocol after the first also has a cost: retraining with the noise model took \HtotFakeAttTwo{} and \HtotFakeAttThree{} hours on \VQPUFakeAttThree{} virtual QPUs. The run of Protocol~1 occupied QMIO for \QMIOWallMin{} minutes, about \QMIOSecPerCircuit{}\,s per circuit, including the connection and the loading of the model and the data. The ten runs of Protocol~3 took place in four consecutive reservations, from 21:42 on 2 December to 01:53 on 3 December.

\paragraph{Computational cost.} Table~\ref{tab:cost} summarises the cost of the quantum heads. In exact simulation, one training epoch of VQC AE32-Amp on ONT took \HepochRzeroAEthirtytwoOnt{} hours and ten epochs \HtotRzeroAEthirtytwoOnt{} hours. The classical heads train in less than half an hour \citep{lazaro2026latefusion}. Training with the parameter-shift rule and shots is more expensive. On CUNQA, with between \VQPUPSAEthirtytwoIll{} and \VQPUPSAEthirtytwoOnt{} virtual QPUs per model, one epoch took between \HepochPSAEeightIll{} and \HepochPSAEthirtytwoOnt{} hours, and a complete training between \HtotPSAEeightIll{} and \HtotPSAEthirtytwoOnt{} hours. These times are not comparable between models, because the number of virtual QPUs differs and some jobs shared nodes. Without distributed emulation, one epoch of VQC AE8-Amp on Illumina took about \HepochPSLightAnalytic{} hours with analytic expectation values and about \HepochPSLightShots{} hours with 1,024 shots. For the kernels, computing the features took between \KernelFeatMinQKMin{} and \KernelFeatMinQKMax{} minutes for the quantum kernels, about \KernelFeatRatio{} times longer than for the RBF control (\KernelFeatMinRBF{} minutes). This is the time to simulate their circuits, which their closed forms would not need. Fitting the classifier took between \KernelFitMinQKMin{} and \KernelFitMinQKMax{} minutes, against \KernelFitMinRBF{} for the control. A low number of trainable parameters therefore does not imply low cost.

\begin{table}[htbp]
\centering
\small
\caption{Cost of the quantum heads. Times per epoch and, in brackets, for 10 epochs. Kernel times are written as $a+b$: $a$ for computing the quantum feature map (or the RBF features) and $b$ for fitting the classifier, both measured in the configuration runs on HG004 chromosome 21. $^{a}$From the job logs of the runs. The run with 1,024 shots reached the time limit before ten epochs, and its time per epoch is an estimate.}
\label{tab:cost}
\footnotesize
\begin{tabularx}{\textwidth}{>{\raggedright\arraybackslash}p{0.20\textwidth} c >{\raggedright\arraybackslash}p{0.24\textwidth} >{\raggedright\arraybackslash}p{0.18\textwidth} X}
\toprule
\textbf{Head} & \textbf{Qubits} & \textbf{Training} & \textbf{Environment} & \textbf{Time} \\
\midrule
\input{tables/tab_cost_rows.tex} 
\bottomrule
\end{tabularx}
\end{table}

%% file: tables/tab_regimes_rows.tex
Illumina & VQC AE32-Amp (5 qubits) & 198 & 202 & -- \\
Illumina & VQC AE8-Amp (3 qubits) & 284 & 229 & 240 \\
\midrule
ONT & VQC AE32-Amp (5 qubits) & 605 & 597 & -- \\
ONT & VQC AE8-Amp (3 qubits) & 698 & 685 & -- \\

%% file: tables/tab_attempts_rows.tex
1 & FakeQMIO & 14 Oct & 20 Oct & 13, 6, 12$^{a}$ & 1 & 2 & 619 & 0.24 \\
\midrule
2 & FakeQMIO & 16 Nov & 19 Nov & 21, 20, 24 & 1 & -- & 518 & 0.44 \\
\midrule
3 & FakeQMIO & 30 Nov & 2--3 Dec & 21, 20, 24 & 5 & 2 [2--3] & 858 [811--868] & 0.12 [0.12--0.15] \\
3 & Ideal & -- & 2--3 Dec & 21, 20, 24 & 5 & 8 [3--19] & 631 [623--640] & 0.24 [0.20--0.25] \\

%% file: tables/tab_cost_rows.tex
VQC AE32-Amp, ONT & 5 & R0: adjoint, exact & CUNQA (exact) & 3.8\,h/epoch (37.7\,h) \\
VQC AE8-Amp, ONT & 3 & R0: adjoint, exact & CUNQA (exact) & 1.6\,h/epoch (16.0\,h) \\
VQC AE8-Amp, Illumina & 3 & PS, analytic & PennyLane \texttt{lightning} & $\approx$5.8\,h/epoch$^{a}$ \\
VQC AE8-Amp, Illumina & 3 & PS, 1,024 shots & PennyLane \texttt{lightning} & $\approx$10.9\,h/epoch$^{a}$ \\
VQC AE8-Amp, Illumina & 3 & R1: PS, 10k shots & CUNQA, 16 vQPUs & 3.31\,h/epoch (33.1\,h) \\
VQC AE32-Amp, Illumina & 5 & R1: PS, 10k shots & CUNQA, 15 vQPUs & 6.83\,h/epoch (68.3\,h) \\
VQC AE8-Amp, ONT & 3 & R1: PS, 10k shots & CUNQA, 19 vQPUs & 5.57\,h/epoch (55.7\,h) \\
VQC AE32-Amp, ONT & 5 & R1: PS, 10k shots & CUNQA, 30 vQPUs & 9.47\,h/epoch (94.7\,h) \\
VQC AE8-Amp, Illumina & 3 & R2: PS, 10k shots, FakeQMIO & CUNQA, 19 vQPUs & 6.30\,h/epoch (63.0\,h) \\
VQC AE8-Amp, Illumina & 3 & QMIO inference, R2 model (999 circuits, 1,000 shots) & QMIO & 1,579\,s (1.6\,s/circuit) \\
\midrule
RBF Concat Full GW & -- & Nystr\"om (2,048), LinearSVC & exact &  3 + 58\,min \\
QK Concat Full-Amp GW & 12 & Nystr\"om (2,048), LinearSVC & exact &  33 + 62\,min \\
QK Dual AE32-Amp GW & 5 & Nystr\"om (1,024), LinearSVC & exact &  31 + 18\,min \\
QK Fused AE8-Angle GW & 8 & Nystr\"om (2,048), LinearSVC & exact &  31 + 42\,min \\
\midrule
Classical MLP heads & -- & 10 epochs & GPU & $<$\,0.5\,h (single GPU) \\

%% file: sections/05_discussion.tex
\section{Discussion}

Placed on top of DeepVariant, quantum heads reach the accuracy of classical heads that receive the same input, provided that the representation is not compressed too far. The improvement over DeepVariant has another origin: it comes from combining two sequencing technologies. Classical fusion heads, a classical kernel and quantum kernels reach essentially the same error counts. Our working hypothesis, that quantum heads would improve on classical heads trained on the same representation, is therefore not supported. What the study does show is that a mature genomic pipeline can host a quantum component at the representation level, without changing the caller.

Without the classical controls, the reduction in errors would have been attributed to the quantum kernels. We consider this the main methodological lesson of the study: QML results on realistic data should be reported against classical models with the same input, and against their seed variability.

On the path to hardware, emulation was informative up to a point. The step from 5 to 3 qubits cost accuracy before any noise was present. Finite shots caused no appreciable loss. The noise model caused none either when the model was trained with it, and a clear loss when it was not. Noise-aware training is thus worth doing in emulation: it removes the loss from the modelled noise.

Noise-aware training did not, however, prepare the model for the device. Under three versions of the protocol, each stricter than the one before, the model that made \ErrAttOneTrFakeEvFakeCalQ{} or \ErrAttThreeTrFakeEvFakeCalQMax{} errors with the noise model made between \ErrAttTwoTrFakeEvQMIO{} and \ErrAttThreeTrFakeEvQMIOMax{} on QMIO. Training and running within the same calibration week and on the same physical qubits did not help, and neither did running the model as soon as its training ended. Under the strictest protocol, the model trained without noise made fewer errors on the device than the model trained with the noise model. For this circuit and these calibrations, FakeQMIO did not reproduce the behaviour of QMIO, and agreement between ideal simulation and the noise model gave no indication of the result on hardware.

The runs of one session agree with each other, so the gap is not explained by shot noise or by fluctuations within a session. Something systematic separates the emulated device from the real one, and we did not identify it. A noise model built from calibration data describes relaxation, gate errors and readout errors. Effects that it leaves out, or any difference between the emulated and the real execution chain, may dominate for this circuit. The result on QMIO also changed from one protocol to the next. A different model was trained for each, however, so we cannot separate the drift of the device from the effect of the training.

The practical consequence is that a calibrated noise model is not a substitute for execution on the device, even under a careful protocol. Results obtained with a noise model should be read as results about the noise model. Testing on hardware is also expensive. Each protocol after the first required a new training of about \HtotFakeAttThree{} hours on \VQPUFakeAttThree{} virtual QPUs, in addition to the time on the device. Distributed emulation with CUNQA made shot-based training feasible, but it does not remove this cost, and it limits how often such a protocol can be repeated.

The entire quantum workflow ran inside a production HPC environment rather than through a remote cloud service. The same PennyLane circuits were trained and evaluated in four settings: exact statevector simulators, CUNQA virtual QPUs (ideal and with a noise model built from QMIO's daily calibration), and the QMIO quantum computer itself. All of them were launched from the same Slurm-managed infrastructure as the classical stages of the pipeline. Classical feature extraction, autoencoder compression, quantum inference and downstream analysis therefore shared a single scheduler, filesystem and software stack. Moving from emulation to hardware only required changing the target device, not rewriting the code or moving data off-site. This coupling made it practical to build calibration-matched noise models and to interleave hardware runs with emulations on the same qubit layout.

Integrating quantum processors as accelerators in HPC centres is one of the routes being explored to bring quantum computing to scientific workloads \citep{bacher2025qrmi,burgholzer2026mqss,shehata2026openqse}. The present study shows what such an integration already allows for a genomic task, and where, at present, emulation and device diverge.

%% file: sections/06_limitations.tex
\section{Limitations}

All evaluations are offline. The heads classify the candidates already generated by DeepVariant, and complete variant calls are neither produced nor benchmarked. The multimodal datasets inherit the singleton-locus rule of the companion paper, which excludes loci with more than one candidate in either technology \citep{lazaro2026latefusion}.

Each quantum head is a single training run. No classical head was trained on the compressed vector, so the loss of the 3-qubit head cannot be divided between the autoencoder and the circuit; a classical layer that replaces only the circuit, on the same compressed vector, would separate the two and is left for a revision of this work. The comparison with classical heads relies on their range over five seeds, which is descriptive rather than a statistical test. The models of different execution regimes are trained separately, so differences between regimes include training variability. On QMIO, the five runs of Protocol~3 repeat the execution of one trained model, not its training.

The scope is limited to chromosomes 20 and 21 of four GIAB individuals, three of them from the same family, and to 40$\times$ coverage. Lower coverage is outside the scope of this paper and is left for future work. The larger VQCs and all quantum kernels are evaluated only in ideal or emulated conditions.

The QMIO experiment uses a deliberately reduced model and cannot validate the larger simulated models. It covers one circuit on one device, on \NSub{} candidates and with \QMIOShots{} shots, fewer than the 10,000 used in emulation on the full test set. Protocols~1 and~2 are single runs, and per-candidate outputs were stored only for Protocol~3. No emulated evaluation of the subset is available for Protocol~2. A different model was trained with the noise model for each protocol, so the differences between protocols cannot be assigned to the device, to its calibration or to the training. The protocol was tightened after each result and was not fixed in advance. The cause of the failure on the device is not analysed in this version. The errors on QMIO are systematic and not uniform across classes (Supplementary Figure~\ref{fig:supp-confusion}), which leaves two readings open: the device output no longer carries the class of the candidate, or it carries it in a form that the noise model does not reproduce and that the model, trained in emulation, misreads. The expectation values measured on QMIO in Protocol~3 are stored with their labels, so the two can be separated without further time on the device, by fitting the classical output layer again on them with the circuit unchanged. This analysis is also left for a revision. FakeQMIO reflects one calibration at a time and describes relaxation, gate errors and readout errors; it does not capture the drift of the device or effects that the calibration does not describe. Two of the error counts of the cross-evaluation with the first noise model are recovered from a rounded accuracy and are approximate.

%% file: sections/07_conclusion.tex
\section{Conclusion}

We attached quantum classification heads to the internal representations of DeepVariant and compared them with classical heads on the same inputs. A 5-qubit VQC matched a classical head within its seed variability, whereas a 3-qubit VQC, on a more compressed representation, lost accuracy. Multimodal quantum kernels improved on DeepVariant by as much as classical fusion models, which shows that the gain comes from fusion rather than from the quantum component.

On the path to hardware, finite shots caused no appreciable loss in emulation, and a calibrated noise model caused none when the model was trained with it. On the QMIO quantum computer the outcome was different. Under three versions of the protocol, each stricter than the one before, the 3-qubit model misclassified between \ErrAttTwoTrFakeEvQMIO{} and \ErrAttThreeTrFakeEvQMIOMax{} of \NSub{} candidates, whereas with the noise model built from the calibration in force it misclassified \ErrAttOneTrFakeEvFakeCalQ{} or \ErrAttThreeTrFakeEvFakeCalQMax{}. Under the strictest protocol, the model trained without noise made fewer errors on the device than the model trained with the noise model. For this workflow, emulation was a necessary step, but it did not predict the behaviour of the device, and a stricter protocol did not change that. Before larger models are taken to hardware, the cause of this gap has to be identified on the device itself. The evaluation protocol used here, with matched classical controls, seed ranges and staged execution regimes, does not depend on the current size of quantum devices, and it can be reused to test whether larger and less noisy devices change these conclusions.

%% file: sections/08_declarations.tex
\section*{Data and code availability}
All sequencing data are public (GIAB and ONT Open Data). The DeepVariant processing, the classical heads and the multimodal datasets come from the companion study \citep{lazaro2026latefusion}. Its code is at \url{https://github.com/Lmmp-02/late-fusion-variant-calling} (release v1.0.0) and its datasets are on Zenodo (\url{https://doi.org/10.5281/zenodo.23804373}). The code of the quantum heads, the configuration and outputs of every run, the QMIO calibration files and the scripts that regenerate every figure and table are available at \url{https://gitlab.com/fsas-fujitsu-iqc/public/papers/quantum-heads-variant-calling} (release v1.0.0; code under the MIT licence, data and results under CC BY 4.0). Model checkpoints and the per-candidate predictions of Protocol~3 are archived on Zenodo (\url{https://doi.org/10.5281/zenodo.25242465}). The exploratory HG003 phase used an earlier version of the pipeline and is archived in the same repository.

\section*{Competing interests}
J.L.\ is an employee of FSAS Technologies, a Fujitsu company. J.V.-P.\ and J.D.V.\ work at the Galicia Supercomputing Center (CESGA), which operates the QMIO quantum computer and develops the CUNQA platform used in this study. The authors declare no other competing interests.

\section*{Funding and acknowledgements}
This work was carried out within the Quantum4Health project, funded by the Spanish public business entity Red.es, M.P. under the agreement between Red.es and DigitalES (Asociación Española para la Digitalización) for the development of use cases of quantum technologies in strategic productive sectors (ref. C061/25-SP), within the framework of the Spanish Quantum Technologies Strategy 2025–2030 and the Recovery, Transformation and Resilience Plan. Funded by the European Union – NextGenerationEU. Views and opinions expressed are, however, those of the author(s) only and do not necessarily reflect those of the European Union or the European Commission. Neither the European Union nor the European Commission can be held responsible for them. The funder had no role in the design of the study, the collection, analysis and interpretation of the data, or the writing of the manuscript.

This research project was made possible through the access granted by the Galicia Supercomputing Center (CESGA) to two key parts of its infrastructure. Firstly, its Qmio quantum computing infrastructure with funding from the European Union, through the Operational Programme Galicia 2014-2020 of ERDF\_REACT EU, as part of the European Union's response to the COVID-19 pandemic. Secondly, the supercomputer FinisTerrae III and its permanent data storage system, which have been funded by the NextGeneration EU 2021 Recovery, Transformation and Resilience Plan, ICT2021-006904, and also from the Pluriregional Operational Programme of Spain 2014-2020 of the European Regional Development Fund (ERDF), ICTS-2019-02-CESGA-3, and from the State Programme for the Promotion of Scientific and Technical Research of Excellence of the State Plan for Scientific and Technical Research and Innovation 2013-2016 State subprogramme for scientific and technical infrastructures and equipment of ERDF, CESG15-DE-3114.

The authors thank Alejandro Borrallo (FSAS International Quantum Center, Fujitsu) and Andr\'es G\'omez (CESGA) for managing the project at their institutions and for helpful discussions.

\section*{Author contributions}
Conceptualisation, J.L.; methodology, J.L., N.F.-O., J.V.-P.\ and J.D.V.; software, J.L., N.F.-O., J.V.-P.\ and J.D.V.; investigation, N.F.-O.\ (exploratory phase), J.V.-P.\ and J.D.V.\ (scaled study and QMIO); formal analysis, J.L.; visualisation, J.L.; writing -- original draft, J.L.\ and N.F.-O.; writing -- review and editing, J.L., N.F.-O., J.V.-P.\ and J.D.V.; supervision, J.L.; project administration, J.L. All authors have read and approved the final version of the manuscript.

\section*{Use of large language models}
The authors used AI tools to assist with writing and reviewing code, with data analysis, and with drafting and language editing of the manuscript. The design of the study, the methodology and the interpretation of the results are the authors' own. All authors reviewed all output and take full responsibility for the content of this manuscript.

%% file: supplementary/supplementary.tex
\section{Supplementary material}

\subsection{Exploratory phase on HG003 chromosome 20}\label{sec:supp-hg003}

Before the scaled study, the VQC and kernel heads were developed on HG003 chromosome 20 (Section~\ref{sec:methods-exploratory}). The dataset was restricted to singleton loci and, for candidates available in both technologies, to loci where the two labels agree. Chromosome 20 was divided into 1-Mb windows. Contiguous blocks of windows were assigned to training, validation and test, and one window on each side of the validation and test blocks was discarded as a buffer. The VQC heads were trained on \NTrainExplIll{} candidates in the Illumina view and \NTrainExplOnt{} in the ONT view, and the kernels on \NTrainExplAll{} candidates of the three availability groups. The test blocks contain \NTestExplIll{} candidates in the Illumina view and \NTestExplOnt{} in the ONT view. The results are compared only among heads trained on these data and are not comparable with the HG005 results.

VQCs are unimodal heads trained on one technology. Kernels and classical hybrid heads are multimodal and are evaluated on the candidates of each view. Table~\ref{tab:supp-hg003} gives the macro-F1 of every head in both views, for the checkpoint with the highest validation macro-F1. The kernels are the groupwise versions, trained on the three availability groups.

\begin{table}[htbp]
\centering
\small
\caption{Exploratory phase: macro-F1 on HG003 chromosome 20. Single runs; quantum kernels use an exact kernel matrix. A dash marks a configuration without a valid run: VQC AE8-Amp was not trained on ONT, and the ONT run of VQC AE8-Angle used the autoencoder fitted on Illumina and is not reported.}
\label{tab:supp-hg003}
\begin{tabular}{lcc}
\toprule
\textbf{Head} & \textbf{Illumina view} & \textbf{ONT view} \\
\midrule
\input{tables/tab_hg003_supp_rows.tex} 
\bottomrule
\end{tabular}
\end{table}

\paragraph{Dimensionality reduction.} Principal component analysis and autoencoders were compared as the reduction step. On Illumina representations, a few principal components explain almost all the variance. The whitened components, however, have outliers far outside $[-\pi,\pi]$, so they were rescaled with $\pi\tanh(x/\pi)$ before angle encoding. The autoencoders have the architecture described in Section~\ref{sec:methods-vqc} and were trained for \AEFitEpochs{} epochs with the Adam optimiser, a learning rate of $10^{-3}$ and the mean squared reconstruction error. Their latent vectors stay within $[-\pi,\pi]$ and were used without rescaling. In the angle-encoded VQC on Illumina, the autoencoder reached a macro-F1 of \ExplAngleAEF{}, whereas the principal components reached \ExplAnglePCAF{} after \ExplAnglePCAEpochs{} epochs, a level that the autoencoder had passed after \ExplAngleAEEpochsToPass{} epochs. Autoencoders were therefore used in every reduced configuration.

The autoencoders of this phase were fitted without labels on a subset of the HG003 chromosome 20 candidates that was drawn before the split; about \ExplAEFitTestPct\% of these candidates lie in the test windows. They were also fitted without a fixed seed, so the reduced models of this phase cannot be reproduced exactly. Neither point affects the scaled study, whose autoencoders were fitted again on up to \AEFitRows{} candidates of the HG002 and HG003 training set, with a fixed seed.

\subsubsection{Hybrid variational quantum classifiers}

\begin{figure}[htbp]
    \centering
    \includegraphics[width=\linewidth]{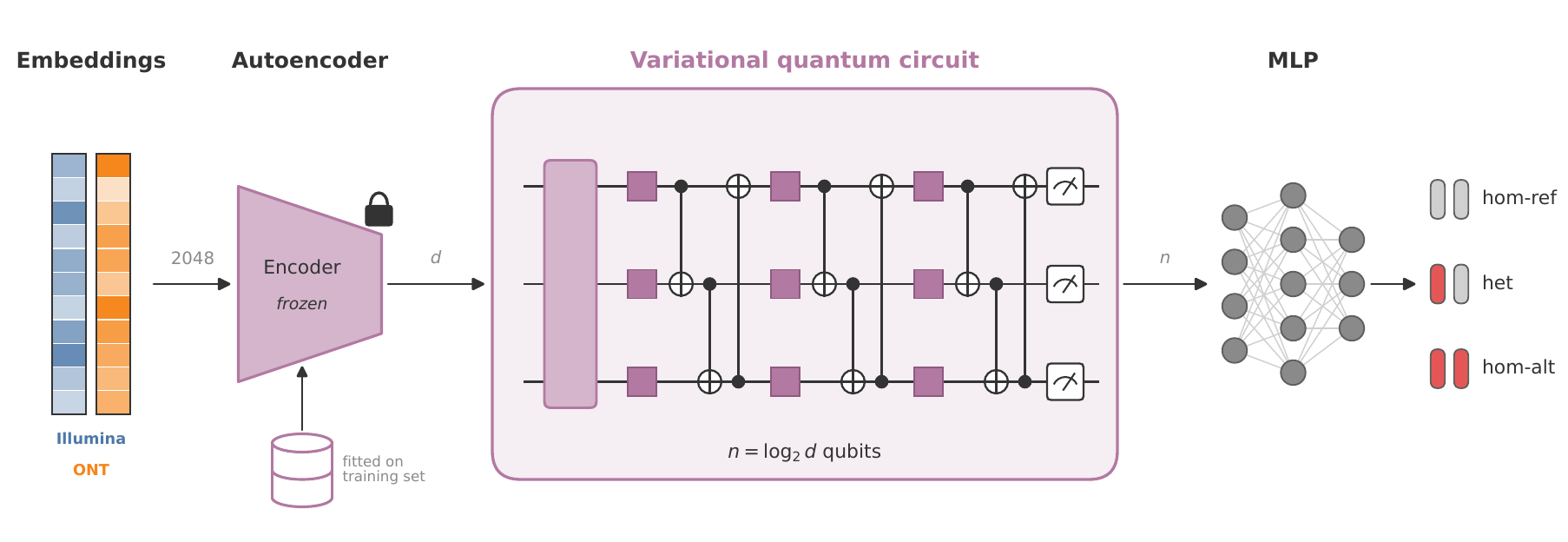}
    \caption{Hybrid quantum--classical classifier. The 2048-dimensional DeepVariant embedding of each candidate (Illumina or ONT) is compressed by the encoder of an autoencoder into a latent vector of dimension $d$. The autoencoder is fitted beforehand on the training set, one per technology, to minimise only the reconstruction error, and its encoder is then frozen. The latent vector is normalised and amplitude-encoded into $n=\log_2 d$ qubits, processed by three variational StronglyEntanglingLayers (see Fig.~\ref{fig:supp-vqc-circuit} for the full circuit). An MLP maps the $n$ expectation values to the three genotype classes: hom-ref, het and hom-alt.}
    \label{fig:supp-vqc-diagram}
\end{figure}

Figure~\ref{fig:supp-vqc-diagram} shows the general structure of the VQC models. Each candidate is represented by its 2048-dimensional DeepVariant embedding, which the frozen encoder of an autoencoder reduces to a latent vector of dimension $d$. The autoencoder is fitted beforehand on the training set, one per technology, without access to the genotype labels. The latent vector is normalised and encoded in the amplitudes of $n=\log_2 d$ qubits. A stack of StronglyEntanglingLayers then processes the state, and the Pauli-$Z$ expectation value of each qubit is measured. A classical MLP maps the $n$ expectation values to the three genotype classes. With $d=8$ and $d=32$, this gives the 3-qubit AE8-Amp and the 5-qubit AE32-Amp models, respectively.

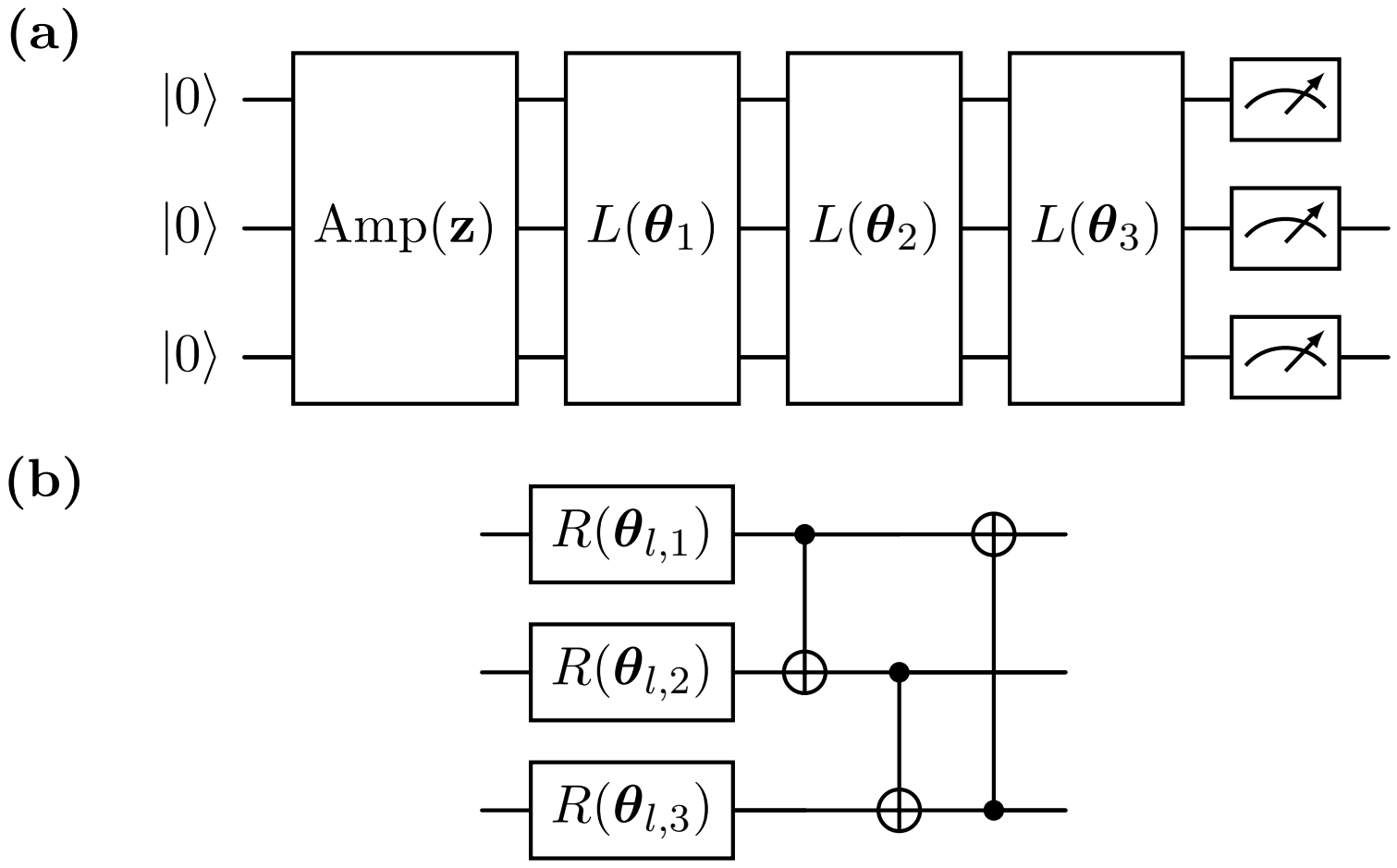
\begin{figure}[htbp]
\centering
\begin{tabular}{@{}c@{\hspace{0.4cm}}c@{}}
\raisebox{-1.2ex}{\textbf{(a)}} &
\begin{quantikz}[row sep=0.3cm, column sep=0.35cm, baseline=(current bounding box.north)]
\lstick{$\ket{0}$} & \gate[wires=3]{\mathrm{Amp}(\mathbf{z})} & \gate[wires=3]{L(\boldsymbol{\theta}_1)} & \gate[wires=3]{L(\boldsymbol{\theta}_2)} & \gate[wires=3]{L(\boldsymbol{\theta}_3)} & \meter{} \\
\lstick{$\ket{0}$} & \qw & \qw & \qw & \qw & \meter{} & \qw \\
\lstick{$\ket{0}$} & \qw & \qw & \qw & \qw & \meter{} & \qw 
\end{quantikz}
\\[0.6cm]
\raisebox{-1.2ex}{\textbf{(b)}} &
\begin{quantikz}[row sep=0.3cm, column sep=0.35cm, baseline=(current bounding box.north)]
& \gate{R(\boldsymbol{\theta}_{l,1})} & \ctrl{1} & \qw      & \targ{}   & \qw \\
& \gate{R(\boldsymbol{\theta}_{l,2})} & \targ{}  & \ctrl{1} & \qw       & \qw \\
& \gate{R(\boldsymbol{\theta}_{l,3})} & \qw      & \targ{}  & \ctrl{-2} & \qw
\end{quantikz}
\end{tabular}
\caption{\textbf{Circuit of VQC AE8-Amp.} (a) The 8-dimensional autoencoder vector $\mathbf{z}$ is encoded in the amplitudes of 3 qubits and processed by three StronglyEntanglingLayers ($L(\boldsymbol{\theta}_l)$). The Pauli-$Z$ expectation value of each qubit is measured and passed to a classical perceptron with one hidden layer of 16 units, which outputs the three genotype classes. (b) One StronglyEntanglingLayer: a general single-qubit rotation $R(\boldsymbol{\theta}_{l,i})$ on each qubit, with three angles per qubit, followed by a ring of CNOT gates. The ring is shown with range 1; its range varies between layers. VQC AE32-Amp has the same structure on 5 qubits.}
\label{fig:supp-vqc-circuit}
\end{figure}

Figure~\ref{fig:supp-vqc-circuit} shows the circuit of VQC AE8-Amp, the model executed on QMIO. The input is the 8-dimensional vector produced by the frozen encoder, encoded in the amplitudes of 3 qubits. Three StronglyEntanglingLayers follow, each applying a general rotation to every qubit and a ring of CNOT gates. The Pauli-$Z$ expectation values of the qubits are the input of a classical perceptron that outputs the three genotype classes. VQC AE32-Amp has the same structure on 5 qubits.

Table~\ref{tab:supp-vqc-params} gives the trainable parameters and the simulated training time of the four configurations explored. The circuit contributes three angles per qubit and layer, and the perceptron maps the $n$ expectation values to 16 hidden units and three outputs. The heads have between \ParamTotVQCMin{} and \ParamTotVQCMax{} trainable parameters. The frozen encoder is not counted: it adds about $\ParamEncoder$ fixed weights. Training time is dominated by the simulation of the circuit and grows with the number of qubits, from about \ExplSecEpochMin{}~s per epoch on 3 qubits to about \ExplSecEpochMax{}~s on 11.

Full-Amp encodes the 2048-dimensional representation without reduction on 11 qubits and was the starting point. It was not carried forward because of its simulation cost. AE8-Angle encodes the 8-dimensional vector as rotation angles on 8 qubits. On Illumina it matched AE32-Amp, with 8 qubits instead of 5 and a longer training time. The number of entangling layers was fixed to three for all configurations, as a compromise between accuracy and simulation cost.

\begin{table}[htbp]
\centering
\small
\caption{Trainable parameters and simulated training time of the VQC configurations explored on HG003 chromosome 20 (Illumina). The circuit has $3\times3\times n$ parameters for $n$ qubits; the perceptron maps $n$ inputs to 16 hidden units and 3 outputs. Frozen autoencoder weights are not counted. Times are per epoch on one Finisterrae~III node (2$\times$32-core Intel Xeon Gold 6338) and are dominated by circuit simulation.}
\label{tab:supp-vqc-params}
\begin{tabular}{lrrrrrc}
\toprule
\textbf{Configuration} & \textbf{Qubits} & \textbf{Circuit} & \textbf{MLP} & \textbf{Total} & \textbf{s/epoch} & \textbf{Scaled study} \\
\midrule
\input{tables/tab_hg003_supp_param.tex} 
\bottomrule
\end{tabular}
\end{table}

\subsubsection{Quantum kernels}\label{sec:supp-kernels}

\paragraph{Fused kernels.} The reduced vectors of the two technologies are averaged over the technologies available for candidate $i$,
\begin{equation}
x^{i}_{f}=\frac{m^{i}_{\mathrm{Ill}}\,x^{i}_{\mathrm{Ill}}+m^{i}_{\mathrm{ONT}}\,x^{i}_{\mathrm{ONT}}}{m^{i}_{\mathrm{Ill}}+m^{i}_{\mathrm{ONT}}},
\end{equation}
where $m^{i}\in\{0,1\}$ indicates whether the technology produced a candidate at that locus. The fused vector is rescaled with $\pi\tanh(x/\pi)$ before encoding. Dimensionality reduction is applied before fusion, so that the autoencoder does not perform part of the fusion.

\paragraph{Concat kernels.} The two 2048-dimensional representations are concatenated and encoded in amplitudes on 12 qubits. A missing technology contributes a block of zeros, so no explicit mask is needed.

\paragraph{Dual kernels.} One kernel is computed per technology. The state of a missing technology is stored as a zero vector, so all its kernel entries are zero and no mask needs to be kept for inference. In the exploratory phase, the two kernels are averaged over the technologies that both candidates share,
\begin{equation}
K^{ij}_{f}=\frac{m^{ij}_{\mathrm{Ill}}K^{ij}_{\mathrm{Ill}}+m^{ij}_{\mathrm{ONT}}K^{ij}_{\mathrm{ONT}}}{m^{ij}_{\mathrm{Ill}}+m^{ij}_{\mathrm{ONT}}},\qquad m^{ij}=m^{i}m^{j}.
\end{equation}
In the scaled study, the two kernels are added without the normalisation. The two forms differ only by a factor of two for pairs of candidates that share both technologies.

\paragraph{Feature map and closed form.} After the amplitude or angle encoding $E(x)$, one ladder of CNOT gates $W$ is applied, so that $|\varphi(x)\rangle = W E(x)|0\rangle$. Because $W$ is unitary and does not depend on the input, it cancels in the fidelity:
\begin{equation}
K(x_i,x_j)=\big|\langle 0|E^\dagger(x_i)\,W^\dagger W\,E(x_j)|0\rangle\big|^2=\big|\langle 0|E^\dagger(x_i)E(x_j)|0\rangle\big|^2 .
\end{equation}
The kernel is therefore fixed by the encoding. For amplitude encoding of real vectors,
\begin{equation}
K(x_i,x_j)=\frac{(x_i\cdot x_j)^2}{\lVert x_i\rVert^2\,\lVert x_j\rVert^2},
\end{equation}
the squared cosine similarity. For angle encoding with one rotation per qubit,
\begin{equation}
K(x_i,x_j)=\prod_{k}\cos^2\!\Big(\frac{x_{i,k}-x_{j,k}}{2}\Big).
\end{equation}
In the variant that repeats the feature map three times (QK Fused AE8-Angle-R3, scaled study only), the ladders lie between encoding layers and do not cancel.

\paragraph{Computation of the kernel.} Instead of running one overlap circuit $E^\dagger(x_j)E(x_i)$ per pair, the statevector of each candidate is simulated once and the fidelities are computed as vectorised inner products. This was far faster than running the overlap circuits and gave the same kernel matrix. At prediction time, the kernel between test and training candidates is computed in the same way, so the training states must be stored.

\paragraph{Groupwise kernels.} Entries between candidates of different availability groups are set to zero. The kernel is then block-diagonal over the groups, which is equivalent to one support-vector machine per group.

\paragraph{Classifier and results.} In the exploratory phase, the support-vector machine was trained on the exact kernel matrix with the default regularisation ($C=1$), and the RBF control used the fixed width given in Section~\ref{sec:methods-kernels}. With the groupwise construction, the three ways of combining the technologies reached a similar level (Table~\ref{tab:supp-hg003}).

\subsection{Misclassified candidates and macro-F1 of all heads}\label{sec:supp-metrics}
Table~\ref{tab:supp-metrics} gives the two metrics of Section~\ref{sec:methods-eval} for every head of Figure~\ref{fig:attribution}.

\begin{table}[htbp]
\centering
\small
\caption{Misclassified candidates and macro-F1 on HG005 at 40$\times$, per view, for the heads of Figure~\ref{fig:attribution}. Quantum heads in exact simulation, single runs. Classical MLP heads: median [range] of the misclassified candidates and median macro-F1 over five seeds.}
\label{tab:supp-metrics}
\begin{tabular}{lcccc}
\toprule
 & \multicolumn{2}{c}{\textbf{Illumina view}} & \multicolumn{2}{c}{\textbf{ONT view}} \\
\cmidrule(lr){2-3}\cmidrule(lr){4-5}
\textbf{Head} & Errors & Macro-F1 & Errors & Macro-F1 \\
\midrule
\input{tables/tab_metrics_supp_rows.tex} 
\bottomrule
\end{tabular}
\end{table}

\subsection{Simple and groupwise kernels}
\begin{table}[htbp]
\centering
\small
\caption{Misclassified candidates on HG005 at 40$\times$ for kernels with and without the groupwise (GW) construction. Kernels: single runs. Classical hybrid heads: median [range] over five seeds, Hybrid-S in the simple column and Hybrid-G in the GW column.}
\label{tab:supp-kernels}
\begin{tabular}{lcccc}
\toprule
 & \multicolumn{2}{c}{\textbf{Illumina view}} & \multicolumn{2}{c}{\textbf{ONT view}} \\
\textbf{Head} & Simple & GW & Simple & GW \\
\midrule
\input{tables/tab_kernels_supp_rows.tex} 
\bottomrule
\end{tabular}
\end{table}

\subsection{Evaluation on the 999-candidate subset}\label{sec:supp-subset}
\begin{figure}[htbp]
  \centering
  \includegraphics[width=\linewidth]{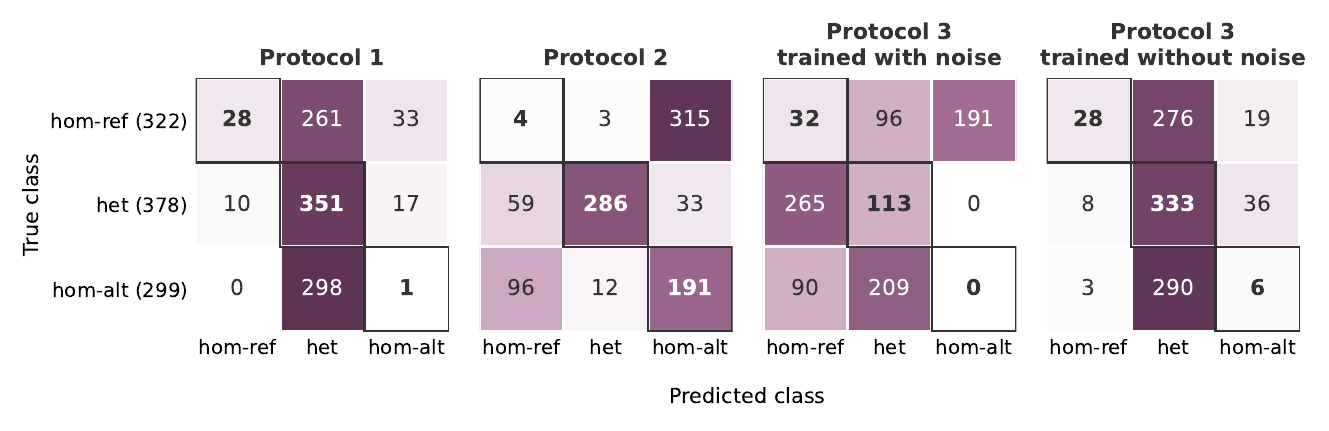}
  \caption{Confusion matrices of VQC AE8-Amp on QMIO, for each protocol (subset of \NSub{} HG005 candidates, Illumina view, \QMIOShots{} shots). Rows: true class, with its number of candidates. Columns: predicted class. Each cell gives the number of candidates, and its shade the share of the true class. Outlined cells: correct classifications. Protocols~1 and~2 are single runs. For Protocol~3, each cell is the median over five runs, so a row may not add up to its class total. The confusion matrices of every run, emulated evaluations included, are in the code repository (\texttt{paper/data/quantum/t\_hg005\_hw\_attempts\_subset999.csv}).}
  \label{fig:supp-confusion}
\end{figure}

Table~\ref{tab:supp-subset} gives all evaluations on the subset of \NSub{} HG005 candidates used for the comparison with QMIO (Section~\ref{sec:methods-regimes}), for the \NAttemptsWord{} protocols of Table~\ref{tab:attempts}. In Protocol~3, the runs of an emulated evaluation differ in the seed of the simulator. Supplementary Figure~\ref{fig:supp-confusion} gives the confusion matrices of the runs on QMIO. Table~\ref{tab:crosseval} gives the cross-evaluation of the models on the full test set. The subset contains 334 candidates available only in Illumina and 665 available in both technologies.

\begin{table}[htbp]
\centering
\small
\caption{Cross-evaluation of VQC AE8-Amp on the full HG005 test set (Illumina view, \NIll{} candidates, 10,000 shots). Rows: training condition. Columns: evaluation condition. Each block uses a model trained with FakeQMIO for the calibration shown and evaluates with the same calibration (the first is the noise model of Protocol~1, the second that of Protocol~3); the model trained ideal is the same in both blocks, and its two ideal evaluations differ only in the sampling of the shots. Errors: misclassified candidates in the three-class task. FP and FN: false positives and false negatives of the binary variant against non-variant decision. Values marked with $\approx$ are recovered from an accuracy rounded to five decimals.}
\label{tab:crosseval}
\begin{tabular}{lcccccccc}
\toprule
 & \multicolumn{4}{c}{\textbf{Evaluated in ideal simulation}} & \multicolumn{4}{c}{\textbf{Evaluated with FakeQMIO}} \\
\cmidrule(lr){2-5}\cmidrule(lr){6-9}
\textbf{Model} & Errors & Macro-F1 & FP & FN & Errors & Macro-F1 & FP & FN \\
\midrule
\input{tables/tab_crosseval_rows.tex} 
\bottomrule
\end{tabular}
\end{table}

\begin{table}[htbp]
\centering
\small
\caption{VQC AE8-Amp on the subset of \NSub{} HG005 candidates (Illumina view, \QMIOShots{} shots): misclassified candidates and macro-F1 for each protocol, training condition (ideal or with FakeQMIO) and evaluation condition. Calibration and physical qubits refer to the evaluation. Several runs: median and range.}
\label{tab:supp-subset}
\footnotesize
\setlength{\tabcolsep}{4pt}
\begin{tabular}{cllcccc}
\toprule
\textbf{Protocol} & \textbf{Trained} & \textbf{Evaluated} & \textbf{Calibration} & \textbf{Qubits} & \textbf{Errors} & \textbf{Macro-F1} \\
\midrule
\input{tables/tab_hw_ladder_rows.tex} 
\bottomrule
\end{tabular}
\end{table}

\subsection{Configuration of the execution regimes}\label{sec:supp-config}
The CUNQA trainings ran on the Qmio cluster of CESGA. Each training used two jobs, each on a 64-core node: one for the training loop (32 cores, 40\,GB) and one for the virtual QPUs (2 cores and 14\,GB per virtual QPU). The number of virtual QPUs was set for each model according to its workload (Table~\ref{tab:cost}). The trainings ran in two batches, with up to 64 virtual QPUs at the same time in the second one. The models of Protocols~2 and~3 were trained later with the noise model, each on \VQPUFakeAttTwo{} virtual QPUs. The PennyLane device that connects the training code to CUNQA is a separate development of CESGA, built on the device API of PennyLane, and will be released as a feature of CUNQA in the future. Table~\ref{tab:supp-circuits} gives the transpiled circuits. On QMIO, circuits were transpiled with optimisation level 1.

\begin{table}[htbp]
\centering
\small
\caption{Transpiled circuits in the native basis of QMIO (\texttt{sx}, \texttt{rz}, \texttt{ecr}). VQC AE32-Amp was not executed on QMIO or with FakeQMIO; its transpiled size is given for reference.}
\label{tab:supp-circuits}
\begin{tabular}{llccccc}
\toprule
\textbf{Circuit} & \textbf{Context} & \textbf{Qubits} & \textbf{Depth} & \texttt{ecr} & \texttt{sx} & \texttt{rz} \\
\midrule
\input{tables/tab_circuits_supp_rows.tex} 
\bottomrule
\end{tabular}
\end{table}

%% file: tables/tab_hg003_supp_rows.tex
DeepVariant & 0.9977 & 0.9973 \\
Unimodal linear & 0.9985 & 0.9974 \\
Unimodal MLP & 0.9982 & 0.9982 \\
Hybrid-G & 0.9995 & 0.9987 \\
\midrule
VQC Full-Amp & 0.9984 & 0.9972 \\
VQC AE32-Amp & 0.9986 & 0.9971 \\
VQC AE8-Amp & 0.9977 & -- \\
VQC AE8-Angle & 0.9986 & -- \\
\midrule
QK Concat Full-Amp GW & 0.9996 & 0.9989 \\
QK Dual AE32-Amp GW & 0.9997 & 0.9989 \\
QK Fused AE8-Angle GW & 0.9995 & 0.9988 \\
QK Fused AE32-Amp GW & 0.9997 & 0.9989 \\

%% file: tables/tab_hg003_supp_param.tex
Full-Amp & 11 & 99 & 243 & 342 & 2003.7 & no \\
AE32-Amp & 5 & 45 & 147 & 192 & 854.4 & yes \\
AE8-Amp & 3 & 27 & 115 & 142 & 561.5 & yes \\
AE8-Angle & 8 & 72 & 195 & 267 & 1414.1 & no \\

%% file: tables/tab_metrics_supp_rows.tex
DeepVariant & 179 & 0.9991 & 712 & 0.9977 \\
Unimodal MLP & 180 [169--206] & 0.9991 & 598 [597--612] & 0.9981 \\
\midrule
VQC AE32-Amp & 198 & 0.9990 & 605 & 0.9981 \\
VQC AE8-Amp & 284 & 0.9985 & 698 & 0.9977 \\
\midrule
Hybrid-S & 64 [56--70] & 0.9997 & 469 [464--474] & 0.9985 \\
Hybrid-G & 53 [44--84] & 0.9997 & 474 [462--476] & 0.9985 \\
RBF Concat Full GW & 54 & 0.9997 & 473 & 0.9985 \\
\midrule
QK Concat Full-Amp GW & 51 & 0.9997 & 471 & 0.9985 \\
QK Dual AE32-Amp GW & 48 & 0.9997 & 470 & 0.9985 \\
QK Fused AE8-Angle GW & 67 & 0.9996 & 468 & 0.9985 \\

%% file: tables/tab_kernels_supp_rows.tex
RBF Concat Full & 62 & 54 & 477 & 473 \\
QK Concat Full-Amp & 46 & 51 & 461 & 471 \\
QK Fused AE8-Angle & 66 & 67 & 465 & 468 \\
QK Fused AE8-Angle-R3 & 61 & 70 & 460 & 465 \\
Hybrid MLP (classical, 5 seeds) & 64 [56--70] & 53 [44--84] & 469 [464--474] & 474 [462--476] \\

%% file: tables/tab_crosseval_rows.tex
\multicolumn{9}{l}{\textit{FakeQMIO with the calibration of 14 October 2026}} \\
Trained ideal & 229 & 0.9988 & 149 & 49 & $\approx$2,686 & 0.9856 & 825 & 12 \\
Trained with FakeQMIO & $\approx$252 & 0.9987 & 92 & 110 & 240 & 0.9987 & 156 & 44 \\
\midrule
\multicolumn{9}{l}{\textit{FakeQMIO with the calibration of 30 November 2026}} \\
Trained ideal & 235 & 0.9988 & 151 & 51 & 1,394 & 0.9927 & 971 & 12 \\
Trained with FakeQMIO & 297 & 0.9984 & 82 & 124 & 253 & 0.9987 & 170 & 54 \\

%% file: tables/tab_hw_ladder_rows.tex
-- & DeepVariant & -- & -- & -- & 3 & 0.9971 \\
\midrule
1 & Ideal & Ideal & -- & -- & 2 & 0.9981 \\
1 & Ideal & FakeQMIO & 14/10/2026 & 21, 20, 24 & 48 & 0.9519 \\
1 & Ideal & FakeQMIO & 20/10/2026 & 13, 6, 12 & 218 & 0.7836 \\
1 & FakeQMIO & Ideal & -- & -- & 3 & 0.9971 \\
1 & FakeQMIO & FakeQMIO & 14/10/2026 & 21, 20, 24 & 2 & 0.9981 \\
1 & FakeQMIO & FakeQMIO & 20/10/2026 & 13, 6, 12 & 2 & 0.9981 \\
1 & FakeQMIO & QMIO & 20/10/2026 & 13, 6, 12 & 619 & 0.2354 \\
\midrule
2 & FakeQMIO & QMIO & 19/11/2026 & 21, 20, 24 & 518 & 0.4383 \\
\midrule
3 & Ideal & Ideal (5 runs) & -- & -- & 2 & 0.9981 \\
3 & Ideal & FakeQMIO (5 runs) & 30/11/2026 & 21, 20, 24 & 9 [3--19] & 0.9913 [0.9817--0.9971] \\
3 & Ideal & FakeQMIO (5 runs) & 02/12/2026 & 21, 20, 24 & 8 [3--19] & 0.9922 [0.9817--0.9971] \\
3 & Ideal & QMIO (5 runs) & 02/12/2026 & 21, 20, 24 & 631 [623--640] & 0.2404 [0.1954--0.2527] \\
3 & FakeQMIO & Ideal (5 runs) & -- & -- & 2 [2--3] & 0.9981 [0.9971--0.9981] \\
3 & FakeQMIO & FakeQMIO (5 runs) & 30/11/2026 & 21, 20, 24 & 2 [2--3] & 0.9981 [0.9971--0.9981] \\
3 & FakeQMIO & FakeQMIO (5 runs) & 02/12/2026 & 21, 20, 24 & 2 [2--3] & 0.9981 [0.9971--0.9981] \\
3 & FakeQMIO & QMIO (5 runs) & 02/12/2026 & 21, 20, 24 & 858 [811--868] & 0.1226 [0.1152--0.1524] \\

%% file: tables/tab_circuits_supp_rows.tex
VQC AE8-Amp & QMIO execution & 3 & 139 & 30 & 96 & 115 \\
VQC AE8-Amp & FakeQMIO training & 3 & 147 & 30 & 97 & 131 \\
VQC AE32-Amp & reference only & 5 & 457 & 132 & 367 & 439 \\

%% file: refs.bib
@article{poplin2018deepvariant,
	title = {A universal {SNP} and small-indel variant caller using deep neural networks},
	volume = {36},
	doi = {10.1038/nbt.4235},
	number = {10},
	journal = {Nature Biotechnology},
	author = {Poplin, Ryan and others},
	year = {2018},
	pages = {983--987},
}

@article{gurianova2026rethinking,
	title = {Rethinking {DeepVariant}: {Efficient} {Neural} {Architectures} for {Intelligent} {Variant} {Calling}},
	volume = {27},
	doi = {10.3390/ijms27010513},
	journal = {International Journal of Molecular Sciences},
	author = {Gurianova, Anastasiia and Pestruilova, Anastasiia and Beliaeva, Aleksandra and Kasianov, Artem and Mikhailova, Liudmila and Guguchkin, Egor and Karpulevich, Evgeny},
	month = jan,
	year = {2026},
	pages = {513},
}

@article{preskill2018nisq,
	title = {Quantum {Computing} in the {NISQ} era and beyond},
	volume = {2},
	doi = {10.22331/q-2018-08-06-79},
	journal = {Quantum},
	author = {Preskill, John},
	year = {2018},
	pages = {79},
}

@article{biamonte2017qml,
	title = {Quantum machine learning},
	volume = {549},
	doi = {10.1038/nature23474},
	number = {7671},
	journal = {Nature},
	author = {Biamonte, Jacob and Wittek, Peter and Pancotti, Nicola and Rebentrost, Patrick and Wiebe, Nathan and Lloyd, Seth},
	year = {2017},
	pages = {195--202},
}

@article{cerezo2021vqa,
	title = {Variational quantum algorithms},
	volume = {3},
	doi = {10.1038/s42254-021-00348-9},
	number = {9},
	journal = {Nature Reviews Physics},
	author = {Cerezo, M. and others},
	year = {2021},
	pages = {625--644},
}

@article{mitarai2018qcl,
	title = {Quantum circuit learning},
	volume = {98},
	doi = {10.1103/PhysRevA.98.032309},
	number = {3},
	journal = {Physical Review A},
	author = {Mitarai, Kosuke and Negoro, Makoto and Kitagawa, Masahiro and Fujii, Keisuke},
	year = {2018},
	pages = {032309},
}

@article{schuld2020classifiers,
	title = {Circuit-centric quantum classifiers},
	volume = {101},
	doi = {10.1103/PhysRevA.101.032308},
	number = {3},
	journal = {Physical Review A},
	author = {Schuld, Maria and Bocharov, Alex and Svore, Krysta M. and Wiebe, Nathan},
	year = {2020},
	pages = {032308},
}

@article{schuld2021encoding,
	title = {Effect of data encoding on the expressive power of variational quantum-machine-learning models},
	volume = {103},
	doi = {10.1103/PhysRevA.103.032430},
	journal = {Physical Review A},
	author = {Schuld, Maria and Sweke, Ryan and Meyer, Johannes Jakob},
	year = {2021},
	pages = {032430},
}

@article{plesch2011stateprep,
	title = {Quantum-state preparation with universal gate decompositions},
	volume = {83},
	doi = {10.1103/PhysRevA.83.032302},
	journal = {Physical Review A},
	author = {Plesch, Martin and Brukner, Časlav},
	year = {2011},
	pages = {032302},
}

@article{araujo2021divide,
	title = {A divide-and-conquer algorithm for quantum state preparation},
	volume = {11},
	doi = {10.1038/s41598-021-85474-1},
	journal = {Scientific Reports},
	author = {Araujo, Israel F. and Park, Daniel K. and Petruccione, Francesco and da Silva, Adenilton J.},
	year = {2021},
	pages = {6329},
}

@article{mcclean2018barren,
	title = {Barren plateaus in quantum neural network training landscapes},
	volume = {9},
	doi = {10.1038/s41467-018-07090-4},
	journal = {Nature Communications},
	author = {McClean, Jarrod R. and Boixo, Sergio and Smelyanskiy, Vadim N. and Babbush, Ryan and Neven, Hartmut},
	year = {2018},
	pages = {4812},
}

@article{cerezo2021costbp,
	title = {Cost function dependent barren plateaus in shallow parametrized quantum circuits},
	volume = {12},
	doi = {10.1038/s41467-021-21728-w},
	journal = {Nature Communications},
	author = {Cerezo, M. and Sone, Akira and Volkoff, Tyler and Cincio, Lukasz and Coles, Patrick J.},
	year = {2021},
	pages = {1791},
}

@article{mari2020transfer,
	title = {Transfer learning in hybrid classical-quantum neural networks},
	volume = {4},
	doi = {10.22331/q-2020-10-09-340},
	journal = {Quantum},
	author = {Mari, Andrea and Bromley, Thomas R. and Izaac, Josh and Schuld, Maria and Killoran, Nathan},
	year = {2020},
	pages = {340},
}

@article{larose2020encodings,
	title = {Robust data encodings for quantum classifiers},
	volume = {102},
	doi = {10.1103/PhysRevA.102.032420},
	journal = {Physical Review A},
	author = {LaRose, Ryan and Coyle, Brian},
	year = {2020},
	pages = {032420},
}

@article{huang2021power,
	title = {Power of data in quantum machine learning},
	volume = {12},
	doi = {10.1038/s41467-021-22539-9},
	journal = {Nature Communications},
	author = {Huang, Hsin-Yuan and Broughton, Michael and Mohseni, Masoud and Babbush, Ryan and Boixo, Sergio and Neven, Hartmut and McClean, Jarrod R.},
	year = {2021},
	pages = {2631},
}

@inproceedings{kubler2021inductive,
	title = {The inductive bias of quantum kernels},
	volume = {34},
	booktitle = {Advances in {Neural} {Information} {Processing} {Systems}},
	author = {Kübler, Jonas M. and Buchholz, Simon and Schölkopf, Bernhard},
	year = {2021},
	pages = {12661--12673},
}

@article{thanasilp2024concentration,
	title = {Exponential concentration in quantum kernel methods},
	volume = {15},
	doi = {10.1038/s41467-024-49287-w},
	journal = {Nature Communications},
	author = {Thanasilp, Supanut and Wang, Samson and Cerezo, M. and Holmes, Zoë},
	year = {2024},
	pages = {5200},
}

@article{shaydulin2022bandwidth,
	title = {Importance of kernel bandwidth in quantum machine learning},
	volume = {106},
	doi = {10.1103/PhysRevA.106.042407},
	journal = {Physical Review A},
	author = {Shaydulin, Ruslan and Wild, Stefan M.},
	year = {2022},
	pages = {042407},
}

@misc{ghukasyan2023qcmkl,
	title = {Quantum-classical multiple kernel learning},
	author = {Ghukasyan, Ara and Baker, Jack S. and Goktas, Oktay and Carrasquilla, Juan and Radha, Santosh Kumar},
	year = {2023},
	eprint = {2305.17707},
	archivePrefix = {arXiv},
	note = {arXiv:2305.17707},
}

@article{outeiral2021wires,
	title = {The prospects of quantum computing in computational molecular biology},
	volume = {11},
	doi = {10.1002/wcms.1481},
	number = {1},
	journal = {WIREs Computational Molecular Science},
	author = {Outeiral, Carlos and Strahm, Martin and Shi, Jiye and Morris, Garrett M. and Benjamin, Simon C. and Deane, Charlotte M.},
	year = {2021},
	pages = {e1481},
}

@article{li2018tfbinding,
	title = {Quantum annealing versus classical machine learning applied to a simplified computational biology problem},
	volume = {4},
	doi = {10.1038/s41534-018-0060-8},
	journal = {npj Quantum Information},
	author = {Li, Richard Y. and Di Felice, Rosa and Rohs, Remo and Lidar, Daniel A.},
	year = {2018},
	pages = {14},
}

@article{wang2021nisqkernels,
	title = {Towards understanding the power of quantum kernels in the {NISQ} era},
	volume = {5},
	doi = {10.22331/q-2021-08-30-531},
	journal = {Quantum},
	author = {Wang, Xinbiao and Du, Yuxuan and Luo, Yong and Tao, Dacheng},
	year = {2021},
	pages = {531},
}

@article{wang2021nibp,
	title = {Noise-induced barren plateaus in variational quantum algorithms},
	volume = {12},
	doi = {10.1038/s41467-021-27045-6},
	journal = {Nature Communications},
	author = {Wang, Samson and Fontana, Enrico and Cerezo, M. and Sharma, Kunal and Sone, Akira and Cincio, Lukasz and Coles, Patrick J.},
	year = {2021},
	pages = {6961},
}

@article{heyraud2022noisykernels,
	title = {Noisy quantum kernel machines},
	volume = {106},
	doi = {10.1103/PhysRevA.106.052421},
	journal = {Physical Review A},
	author = {Heyraud, Valentin and Li, Zejian and Denis, Zakari and Le Boité, Alexandre and Ciuti, Cristiano},
	year = {2022},
	pages = {052421},
}

@inproceedings{wang2022quantumnat,
	title = {{QuantumNAT}: {Quantum} noise-aware training with noise injection, quantization and normalization},
	doi = {10.1145/3489517.3530400},
	booktitle = {Proceedings of the 59th {ACM}/{IEEE} {Design} {Automation} {Conference} ({DAC})},
	author = {Wang, Hanrui and Gu, Jiaqi and Ding, Yongshan and Li, Zirui and Chong, Frederic T. and Pan, David Z. and Han, Song},
	year = {2022},
	pages = {1--6},
}

@article{peters2021highdim,
	title = {Machine learning of high dimensional data on a noisy quantum processor},
	volume = {7},
	doi = {10.1038/s41534-021-00498-9},
	journal = {npj Quantum Information},
	author = {Peters, Evan and Caldeira, João and Ho, Alan and Leichenauer, Stefan and Mohseni, Masoud and Neven, Hartmut and Spentzouris, Panagiotis and Strain, Doug and Perdue, Gabriel N.},
	year = {2021},
	pages = {161},
}

@article{proctor2020drift,
	title = {Detecting and tracking drift in quantum information processors},
	volume = {11},
	doi = {10.1038/s41467-020-19074-4},
	journal = {Nature Communications},
	author = {Proctor, Timothy and Revelle, Melissa and Nielsen, Erik and Rudinger, Kenneth and Lobser, Daniel and Maunz, Peter and Blume-Kohout, Robin and Young, Kevin},
	year = {2020},
	pages = {5396},
}

@article{kathuria2020genomic,
	title = {Implementation of a {Hamming} distance–like genomic quantum classifier using inner products on ibmqx2 and ibmq\_16\_melbourne},
	volume = {2},
	doi = {10.1007/s42484-020-00017-7},
	journal = {Quantum Machine Intelligence},
	author = {Kathuria, Kunal and Ratan, Aakrosh and McConnell, Michael and Bekiranov, Stefan},
	year = {2020},
	pages = {7},
}

@article{marchetti2022bib,
	title = {Quantum computing algorithms: getting closer to critical problems in computational biology},
	volume = {23},
	doi = {10.1093/bib/bbac437},
	number = {6},
	journal = {Briefings in Bioinformatics},
	author = {Marchetti, Laura and Nifosì, Riccardo and Martelli, Pier Luigi and Da Pozzo, Eleonora and Cappello, Valentina and Banterle, Francesco and Trincavelli, Maria Letizia and Martini, Claudia and D'Elia, Massimo},
	year = {2022},
	pages = {bbac437},
}

@article{nalecz2024mapping,
	title = {Quantum computing in bioinformatics: a systematic review mapping},
	volume = {25},
	doi = {10.1093/bib/bbae391},
	number = {5},
	journal = {Briefings in Bioinformatics},
	author = {Nałęcz-Charkiewicz, Katarzyna and Charkiewicz, Kamil and Nowak, Robert M.},
	year = {2024},
	pages = {bbae391},
}

@article{bergholm2022pennylane,
	title = {{PennyLane}: {Automatic} differentiation of hybrid quantum-classical computations},
	doi = {10.48550/arXiv.1811.04968},
	journal = {arXiv preprint arXiv:1811.04968},
	author = {Bergholm, Ville and others},
	year = {2022},
}

@article{perezsalinas2020reuploading,
	title = {Data re-uploading for a universal quantum classifier},
	volume = {4},
	doi = {10.22331/q-2020-02-06-226},
	journal = {Quantum},
	author = {Pérez-Salinas, Adrián and Cervera-Lierta, Alba and Gil-Fuster, Elies and Latorre, José I.},
	year = {2020},
	pages = {226},
}

@article{schuld2019hilbert,
	title = {Quantum {Machine} {Learning} in {Feature} {Hilbert} {Spaces}},
	volume = {122},
	doi = {10.1103/PhysRevLett.122.040504},
	number = {4},
	journal = {Physical Review Letters},
	author = {Schuld, Maria and Killoran, Nathan},
	year = {2019},
	pages = {040504},
}

@article{havlicek2019feature,
	title = {Supervised learning with quantum-enhanced feature spaces},
	volume = {567},
	doi = {10.1038/s41586-019-0980-2},
	number = {7747},
	journal = {Nature},
	author = {Havlíček, Vojtěch and others},
	year = {2019},
	pages = {209--212},
}

@article{cortes1995svm,
	title = {Support-vector networks},
	volume = {20},
	doi = {10.1007/BF00994018},
	number = {3},
	journal = {Machine Learning},
	author = {Cortes, Corinna and Vapnik, Vladimir},
	year = {1995},
	pages = {273--297},
}

@article{gonen2011mkl,
	title = {Multiple {Kernel} {Learning} {Algorithms}},
	volume = {12},
	number = {64},
	journal = {Journal of Machine Learning Research},
	author = {Gönen, Mehmet and Alpaydın, Ethem},
	year = {2011},
	pages = {2211--2268},
}

@article{li2025multiview,
	title = {Quantum {Multi}-view {Kernel} {Learning} with {Local} {Information}},
	doi = {10.48550/arXiv.2505.16484},
	journal = {arXiv preprint arXiv:2505.16484},
	author = {Li, Jing and Song, Y. and Qin, S. and Gao, F.},
	year = {2025},
}

@article{vazquez2025cunqa,
	title = {{CUNQA}: a {Distributed} {Quantum} {Computing} emulator for {HPC}},
	doi = {10.48550/arXiv.2511.05209},
	journal = {arXiv preprint arXiv:2511.05209},
	author = {Vázquez-Pérez, J. and Expósito-Patiño, D. and Losada, M. and Carballido, Á. and Gómez, A. and Pena, T. F.},
	year = {2025},
}

@article{gambardella2025joint,
	title = {Joint processing of long- and short-read sequencing data with deep learning improves variant calling},
	volume = {5},
	doi = {10.1016/j.crmeth.2025.101107},
	number = {7},
	journal = {Cell Reports Methods},
	author = {Gambardella, Giuseppe},
	year = {2025},
	pages = {101107},
}

@article{lazaro2026latefusion,
	title = {When {Does} a {Second} {Sequencing} {Technology} {Help}? {Late} {Fusion} of {Technology}-{Specific} {DeepVariant} {Models} under {Reduced} {Coverage}},
	doi = {10.64898/2026.12.13.772561},
	journal = {bioRxiv preprint},
	author = {Lazaro, Javier and Meseguer, Luisa and Solís, Mario and Borrallo, Alejandro and Álvarez, Elena},
	year = {2026},
}

@inproceedings{williams2001nystrom,
	title = {Using the {Nyström} {Method} to {Speed} {Up} {Kernel} {Machines}},
	volume = {13},
	booktitle = {Advances in {Neural} {Information} {Processing} {Systems}},
	author = {Williams, Christopher K. I. and Seeger, Matthias},
	year = {2001},
}

@article{schuld2019gradients,
	title = {Evaluating analytic gradients on quantum hardware},
	volume = {99},
	doi = {10.1103/PhysRevA.99.032331},
	number = {3},
	journal = {Physical Review A},
	author = {Schuld, Maria and Bergholm, Ville and Gogolin, Christian and Izaac, Josh and Killoran, Nathan},
	year = {2019},
	pages = {032331},
}

@misc{jones2020adjoint,
	title = {Efficient calculation of gradients in classical simulations of variational quantum algorithms},
	author = {Jones, Tyson and Gacon, Julien},
	year = {2020},
	eprint = {2009.02823},
	archivePrefix = {arXiv},
	primaryClass = {quant-ph},
	note = {arXiv:2009.02823},
}

@article{schnabel2025scrutiny,
	title = {Quantum kernel methods under scrutiny: a benchmarking study},
	volume = {7},
	issn = {2524-4906, 2524-4914},
	shorttitle = {Quantum kernel methods under scrutiny},
	url = {https://link.springer.com/10.1007/s42484-025-00273-5},
	doi = {10.1007/s42484-025-00273-5},
	language = {en},
	number = {1},
	urldate = {2026-11-20},
	journal = {Quantum Machine Intelligence},
	author = {Schnabel, Jan and Roth, Marco},
	month = jun,
	year = {2025},
	pages = {58},
}

@inproceedings{kolle2024disentangling,
	address = {Rome, Italy},
	title = {Disentangling {Quantum} and {Classical} {Contributions} in {Hybrid} {Quantum} {Machine} {Learning} {Architectures}},
	isbn = {978-989-758-680-4},
	url = {https://www.scitepress.org/DigitalLibrary/Link.aspx?doi=10.5220/0012381600003636},
	doi = {10.5220/0012381600003636},
	urldate = {2026-11-20},
	booktitle = {Proceedings of the 16th {International} {Conference} on {Agents} and {Artificial} {Intelligence}},
	publisher = {SCITEPRESS - Science and Technology Publications},
	author = {Kölle, Michael and Maurer, Jonas and Altmann, Philipp and Sünkel, Leo and Stein, Jonas and Linnhoff-Popien, Claudia},
	year = {2024},
	pages = {649--656},
}

@article{wang2025creep,
	title = {Let the quantum creep in: designing quantum neural network models by gradually swapping out classical components},
	volume = {7},
	issn = {2524-4906, 2524-4914},
	shorttitle = {Let the quantum creep in},
	url = {https://link.springer.com/10.1007/s42484-025-00287-z},
	doi = {10.1007/s42484-025-00287-z},
	language = {en},
	number = {1},
	urldate = {2026-11-20},
	journal = {Quantum Machine Intelligence},
	author = {Wang, Peiyong and Myers, Casey R. and Hollenberg, Lloyd C. L. and Parampalli, Udaya},
	month = jun,
	year = {2025},
	pages = {62},
}

@article{decoodt2023cardiomegaly,
	title = {Hybrid {Classical}–{Quantum} {Transfer} {Learning} for {Cardiomegaly} {Detection} in {Chest} {X}-rays},
	volume = {9},
	issn = {2313-433X},
	url = {https://www.mdpi.com/2313-433X/9/7/128},
	doi = {10.3390/jimaging9070128},
	language = {en},
	number = {7},
	urldate = {2026-11-20},
	journal = {Journal of Imaging},
	author = {Decoodt, Pierre and Liang, Tan Jun and Bopardikar, Soham and Santhanam, Hemavathi and Eyembe, Alfaxad and Garcia-Zapirain, Begonya and Sierra-Sosa, Daniel},
	month = jun,
	year = {2023},
	pages = {128},
}

@article{azevedo2022breast,
	title = {Quantum transfer learning for breast cancer detection},
	volume = {4},
	issn = {2524-4906, 2524-4914},
	url = {https://link.springer.com/10.1007/s42484-022-00062-4},
	doi = {10.1007/s42484-022-00062-4},
	language = {en},
	number = {1},
	urldate = {2026-11-20},
	journal = {Quantum Machine Intelligence},
	author = {Azevedo, Vanda and Silva, Carla and Dutra, Inês},
	month = jun,
	year = {2022},
	pages = {5},
}

@article{maurizio2025genomics,
	title = {Quantum {Computing} for {Genomics}: {Conceptual} {Challenges} and {Practical} {Perspectives}},
	volume = {3},
	issn = {2835-8279},
	shorttitle = {Quantum {Computing} for {Genomics}},
	url = {https://link.aps.org/doi/10.1103/h49j-bsc6},
	doi = {10.1103/h49j-bsc6},
	language = {en},
	number = {4},
	urldate = {2026-11-20},
	journal = {PRX Life},
	author = {Maurizio, Aurora and Mazzola, Guglielmo},
	month = oct,
	year = {2025},
	pages = {047001},
}

@article{nassir2025precision,
	title = {Quantum computing and the implementation of precision medicine},
	volume = {10},
	issn = {2056-7944},
	url = {https://www.nature.com/articles/s41525-025-00537-w},
	doi = {10.1038/s41525-025-00537-w},
	language = {en},
	number = {1},
	urldate = {2026-11-20},
	journal = {npj Genomic Medicine},
	author = {Nassir, Nasna and Hashmi, Mohammad Amiruddin and Raji, Kavya Gopan and Jamalalail, Bassam and Maksymowsky, Andrew and Scherer, Stephen W. and Alsheikh-Ali, Alawi and Uddin, Mohammed},
	month = dec,
	year = {2025},
	pages = {80},
}

@article{larocca2025barren,
	title = {Barren plateaus in variational quantum computing},
	volume = {7},
	issn = {2522-5820},
	url = {https://www.nature.com/articles/s42254-025-00813-9},
	doi = {10.1038/s42254-025-00813-9},
	language = {en},
	number = {4},
	urldate = {2026-11-20},
	journal = {Nature Reviews Physics},
	author = {Larocca, Martín and Thanasilp, Supanut and Wang, Samson and Sharma, Kunal and Biamonte, Jacob and Coles, Patrick J. and Cincio, Lukasz and McClean, Jarrod R. and Holmes, Zoë and Cerezo, M.},
	month = mar,
	year = {2025},
	pages = {174--189},
}

@article{cerezo2025simulability,
	title = {Does provable absence of barren plateaus imply classical simulability?},
	volume = {16},
	issn = {2041-1723},
	url = {https://www.nature.com/articles/s41467-025-63099-6},
	doi = {10.1038/s41467-025-63099-6},
	language = {en},
	number = {1},
	urldate = {2026-11-20},
	journal = {Nature Communications},
	author = {Cerezo, M. and Larocca, Martin and García-Martín, Diego and Diaz, N. L. and Braccia, Paolo and Fontana, Enrico and Rudolph, Manuel S. and Bermejo, Pablo and Ijaz, Aroosa and Thanasilp, Supanut and Anschuetz, Eric R. and Holmes, Zoë},
	month = aug,
	year = {2025},
	pages = {7907},
}

@article{cerezo2022challenges,
	title = {Challenges and opportunities in quantum machine learning},
	volume = {2},
	issn = {2662-8457},
	url = {https://www.nature.com/articles/s43588-022-00311-3},
	doi = {10.1038/s43588-022-00311-3},
	language = {en},
	number = {9},
	urldate = {2026-11-20},
	journal = {Nature Computational Science},
	author = {Cerezo, M. and Verdon, Guillaume and Huang, Hsin-Yuan and Cincio, Lukasz and Coles, Patrick J.},
	month = sep,
	year = {2022},
	pages = {567--576},
}

@article{wang2024qmlreview,
	title = {A comprehensive review of quantum machine learning: from {NISQ} to fault tolerance},
	volume = {87},
	issn = {0034-4885, 1361-6633},
	shorttitle = {A comprehensive review of quantum machine learning},
	url = {https://iopscience.iop.org/article/10.1088/1361-6633/ad7f69},
	doi = {10.1088/1361-6633/ad7f69},
	number = {11},
	urldate = {2026-11-20},
	journal = {Reports on Progress in Physics},
	author = {Wang, Yunfei and Liu, Junyu},
	month = nov,
	year = {2024},
	pages = {116402},
}

@misc{bowles2024benchmarking,
	title = {Better than classical? {The} subtle art of benchmarking quantum machine learning models},
	author = {Bowles, Joseph and Ahmed, Shahnawaz and Schuld, Maria},
	year = {2024},
	eprint = {2403.07059},
	archivePrefix = {arXiv},
	primaryClass = {quant-ph},
	note = {arXiv:2403.07059},
}

@misc{freinberger2026hybrid,
	title = {The role of quantum in hybrid quantum-classical neural networks: an empirical assessment},
	author = {Freinberger, Dominik and Moser, Philipp},
	year = {2026},
	eprint = {2601.04732},
	archivePrefix = {arXiv},
	primaryClass = {quant-ph},
	note = {arXiv:2601.04732},
}

@misc{cacheiro2025qmio,
	title = {{QMIO}: A tightly integrated hybrid {HPCQC} system},
	author = {Cacheiro, Javier and Sánchez, Álvaro C. and Rundle, Russell and Long, George B. and Dold, Gavin and Friel, Jamie and Gómez, Andrés},
	year = {2025},
	eprint = {2505.19267},
	archivePrefix = {arXiv},
	primaryClass = {quant-ph},
	note = {arXiv:2505.19267},
}

@article{rehm2024precise,
	title = {Precise image generation on current noisy quantum computing devices},
	volume = {9},
	doi = {10.1088/2058-9565/ad0389},
	number = {1},
	journal = {Quantum Science and Technology},
	author = {Rehm, Florian and Vallecorsa, Sofia and Borras, Kerstin and Krücker, Dirk and Grossi, Michele and Varo, Valle},
	year = {2024},
	pages = {015009},
}

@misc{PyTorch,
      title={PyTorch: An Imperative Style, High-Performance Deep Learning Library}, 
      author={Adam Paszke and Sam Gross and Francisco Massa and Adam Lerer and James Bradbury and Gregory Chanan and Trevor Killeen and Zeming Lin and Natalia Gimelshein and Luca Antiga and Alban Desmaison and Andreas Köpf and Edward Yang and Zach DeVito and Martin Raison and Alykhan Tejani and Sasank Chilamkurthy and Benoit Steiner and Lu Fang and Junjie Bai and Soumith Chintala},
      year={2019},
      eprint={1912.01703},
      archivePrefix={arXiv},
      primaryClass={cs.LG},
      url={https://arxiv.org/abs/1912.01703}, 
}

@inproceedings{burgholzer2026mqss,
	title = {The {Munich} {Quantum} {Software} {Stack}: Connecting End Users, Integrating Diverse Quantum Technologies, Accelerating {HPC}},
	author = {Burgholzer, Lukas and Echavarria, Jorge and Hopf, Patrick and Stade, Yannick and Rovara, Damian and Schmid, Ludwig and Kaya, Erc{\"u}ment and Mete, Burak and Farooqi, Muhammad Nufail and Chung, Minh and De Pascale, Marco and Schulz, Laura and Schulz, Martin and Wille, Robert},
	booktitle = {{SCA/HPCAsia} 2026: Supercomputing Asia and International Conference on High Performance Computing in Asia Pacific Region},
	publisher = {ACM},
	year = {2026},
	doi = {10.1145/3773656.3773669},
}

@misc{bacher2025qrmi,
	title = {Quantum resources in resource management systems},
	author = {Bacher, Utz and Birmingham, Mark and Carothers, Christopher D. and Damin, Andrew and Gonzalez Calaza, Carlos D. and Karnad, Ashwin Kumar and Mensa, Stefano and Moreau, Matthieu and Nober, Aurelien and Ohtani, Munetaka and Rossmannek, Max and Rubin, Philippa and Sahin, M. Emre and Wallis, Oscar and Shehata, Amir and Sitdikov, Iskandar and Wennersteen, Aleksander},
	year = {2025},
	eprint = {2506.10052},
	archivePrefix = {arXiv},
	primaryClass = {quant-ph},
	note = {arXiv:2506.10052},
}

@misc{shehata2026openqse,
	title = {Quantum--{HPC} Software Stacks and the {openQSE} Reference Architecture: A Survey},
	author = {Shehata, Amir and Austin, Brian and Beck, Tom and Burgholzer, Lukas and Chernoguzov, Alex and Churchill, Spencer and Delgado, Andrea and Eckert, Yasuko and Heckey, Jeffery and Kissell, Kevin and Klymko, Katherine and Moles, Josh and Naughton, Thomas and O'Riordan, Lee James and Ortiz Pauyac, Christian and Prawiroatmodjo, Guen and Rrapaj, Ermal and Sahin, Emre and Schindler, Jiri and Schulz, Laura and Stern, Sebastian and Takeshita, Tyler and Tsuji, Miwako and Wallis, Oscar and Wennersteen, Aleksander and Humble, Travis and Schulz, Martin},
	year = {2026},
	eprint = {2604.20912},
	archivePrefix = {arXiv},
	primaryClass = {quant-ph},
	note = {arXiv:2604.20912},
}
